\PassOptionsToPackage{table}{xcolor} %
\PassOptionsToPackage{hyphens}{url} %
\documentclass[letterpaper,twocolumn,10pt]{article}
\usepackage{usenix2019_v3}
\usepackage{graphicx}
\usepackage{tikz}
\usepackage{amsmath}
\usepackage[normalem]{ulem} %

\usepackage{booktabs}
\usepackage{subcaption}
\usepackage[table]{xcolor} %
\usepackage{xspace}
\usepackage{adjustbox} 
\usepackage{float} 
\usepackage{pifont} 
\usepackage{tabularx}
\usepackage{makecell}
\usepackage{enumitem}
\newcommand{\citep}[1]{\cite{#1}}

\usepackage[capitalise,noabbrev]{cleveref}

\newcommand{\cmark}{\textcolor{green!60!black}{\ding{51}}}
\newcommand{\xmark}{\textcolor{red}{\ding{55}}}
\newcommand{\pmark}{\textcolor{orange}{\ding{115}}}

\usepackage{amsmath,booktabs}
\usepackage{algorithm}
\usepackage{algpseudocode}

\definecolor{darkblue}{RGB}{0, 70, 140}

\newcommand{\sys}{\textsc{QuettaSim}\xspace}

\usepackage{amsthm}
\usepackage[most]{tcolorbox}

\newtheorem{observation}{Observation}
\tcolorboxenvironment{observation}{
  enhanced, breakable=false,
  colback=black!3, colframe=black!3,
  borderline west={1.5pt}{0pt}{blue!50!black},
  boxrule=0pt, arc=0pt,
  left=6pt, right=6pt, top=4pt, bottom=4pt,
  before skip=8pt, after skip=8pt
}

\newcommand{\papertitle}{Beyond the Homogeneity Wall: A System-Level Perspective on Emerging Accelerators for Heterogeneous Agent Serving Clusters}

\hypersetup{pdfauthor={Haoran Wu, Can Xiao, Hanzhang Shen, Keran Zheng, Youhe Jiang, Zeyu Cao, Kevin Wong, Cheuk Hang Lau, Zhiwen Mo, Yu Gao, Songqi Wang, Jiayi Nie, Jianyi Cheng, Robert Mullins, Ilia Shumailov, Aaron Zhao}}
\renewcommand{\papertitleheight}{2.3in}
\newcommand{\afterconclusion}{}

\begin{document}
\raggedbottom
\date{}
\pagestyle{plain}
\title{\papertitle}
\author{\normalsize\normalfont Haoran Wu\textsuperscript{\ensuremath{*\,\dagger\,\ddagger}}\enspace Can Xiao\textsuperscript{\ensuremath{*\,\dagger\,\mathsection}}\enspace Hanzhang Shen\textsuperscript{\ensuremath{\mathparagraph}}\enspace Keran Zheng\textsuperscript{\ensuremath{\mathsection}}\enspace Youhe Jiang\textsuperscript{\ensuremath{\ddagger}}\enspace Zeyu Cao\textsuperscript{\ensuremath{\dagger\,\ddagger}}\enspace Kevin Wong\textsuperscript{\ensuremath{\dagger\,\mathsection}}\enspace Cheuk Hang Lau\textsuperscript{\ensuremath{\dagger\,\mathsection}}\\
\normalsize\normalfont Zhiwen Mo\textsuperscript{\ensuremath{\mathsection}}\enspace Yu Gao\textsuperscript{\ensuremath{\diamond}}\enspace Songqi Wang\textsuperscript{\ensuremath{\circ}}\enspace Jiayi Nie\textsuperscript{\ensuremath{\ddagger}}\enspace Jianyi Cheng\textsuperscript{\ensuremath{\diamond}}\enspace Robert Mullins\textsuperscript{\ensuremath{\ddagger}}\enspace Ilia Shumailov\textsuperscript{\ensuremath{\triangle}}\enspace Aaron Zhao\textsuperscript{\ensuremath{\mathsection}}\\[4pt]
\small\normalfont \textsuperscript{\ensuremath{\dagger}}QuettaFlop AI\quad \textsuperscript{\ensuremath{\ddagger}}University of Cambridge\quad \textsuperscript{\ensuremath{\mathsection}}Imperial College London\quad \textsuperscript{\ensuremath{\diamond}}University of Edinburgh\\
\small\normalfont \textsuperscript{\ensuremath{\mathparagraph}}University of Illinois Urbana-Champaign\quad \textsuperscript{\ensuremath{\circ}}The University of Hong Kong\quad \textsuperscript{\ensuremath{\triangle}}University of Oxford}
\maketitle
\begingroup
\renewcommand{\thefootnote}{*}
\footnotetext[0]{Both authors contributed equally to this research.}
\endgroup
\begin{abstract}

Over the past three years, academic researchers have proposed more than 150 accelerator designs for AI inference, and 48 hardware vendors and startups have announced approximately 500 accelerators.\footnote{\label{fn:accelerator-survey}We surveyed architecture and hardware papers and research blogs for academic designs, and vendor blogs, announcements, and chip specifications for industry designs.}
Few studies, however, examine how these accelerators can provide meaningful returns in large, interconnected serving systems. 
To this end, we present \sys{}, a composable framework for cluster-scale LLM serving simulation that enables system-level evaluation of existing and new accelerators. 
\sys{} can extrapolate from a small set of kernel-level measurements to predict end-to-end latency, throughput, power, and cost\footnote{Hourly cluster cost is the sum of the hourly rates of all deployed accelerators.} for realistic multi-turn workloads.
Moreover, \sys{} automatically explores system-level optimizations such as different parallelization strategies, hierarchical KV caching, PD/AF/PDAF disaggregation, and speculative decoding.
We validate \sys{} using real-world measurements in three dimensions: (1) diverse hardware, with 10,000+ profiling runs covering 16 device types from 5 different vendors; (2) large-scale systems, including a production-scale 96-GPU cluster; and (3) real human-agent traces spanning 6 different task types (e.g., coding, personal assistant, etc.) and multiple modalities, including language, image, video, and speech generation.
We then scale \sys{} to simulate more than 100 types of accelerators, including commercially available and emerging hardware, using their official released specifications. 
Our large-scale simulations yield several surprising insights, most notably the identification of a fundamental performance limit for clusters built from a single hardware type today, a phenomenon we term the \emph{homogeneity wall}. 
Through extensive quantitative analysis, we demonstrate that a heterogeneous frontier, where different devices are used for distinct serving stages, can significantly surpass this limit, achieving substantial performance gains over homogeneous deployments.

\end{abstract}

\begin{figure}[!t]
    \centering
    \captionsetup{font=small,skip=3pt}
    \captionsetup[subfigure]{font=footnotesize,skip=1pt}
    \begin{subfigure}[t]{0.46\columnwidth}
        \centering
        \includegraphics[width=\linewidth]{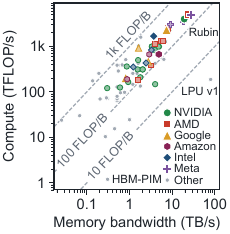}
        \caption{Accelerator characteristics.}
        \label{fig:motivation:devices}
    \end{subfigure}\hfill
    \begin{subfigure}[t]{0.52\columnwidth}
        \centering
        \includegraphics[width=\linewidth]{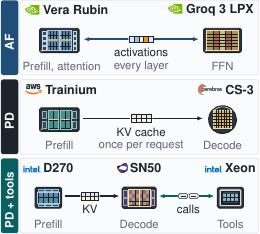}
        \caption{Emerging heterogeneous clusters.}
        \label{fig:motivation:clusters}
    \end{subfigure}

    \vspace{2pt}
    \begin{subfigure}[b]{\columnwidth}
        \centering
        \includegraphics[width=\linewidth]{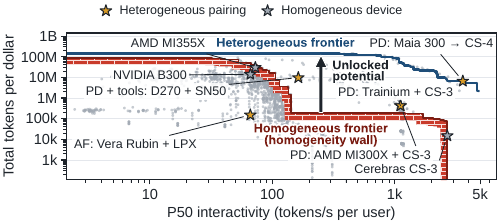}
        \caption{Serving cost efficiency across interactivity targets.}
        \label{fig:motivation:performance}
    \end{subfigure}
    \caption[Increasing hardware diversity and cluster heterogeneity]{
    Increasing hardware diversity and cluster heterogeneity.
    (a) Peak dense BF16/FP16 throughput and memory bandwidth for 108 accelerator types in our survey\textsuperscript{\ref{fn:device-selection}}~\cite{inferencex_hardware,google_tpu_specs,nvidia_rubin_specs,motivation_additional_specs,motivation_extended_specs}.
    (b) Established disaggregation configurations illustrated by vendor designs: attention--FFN (AF) and prefill--decode (PD), including PD with CPU tool execution~\cite{nvidia_groq_lpx,aws_cerebras_inference,intel_sambanova_sc26,intel_sambanova_blueprint}.
    (c) Each frontier shows the upper bound on total tokens per dollar among the evaluated configurations of its cluster type that meet each interactivity target\protect\footnotemark{} for Qwen3.8-Flash-Next on SWE-bench. The arrow marks the potential that heterogeneous serving unlocks over the homogeneous frontier.
}
    \label{fig:motivation}
\end{figure}
\begingroup
\interfootnotelinepenalty=10000
\footnotetext{At each load, P50 interactivity is the reciprocal of median seconds per output token across requests, excluding the first token.}
\endgroup

\section{Introduction}
\label{sec:intro}

\begin{table*}[t]
\caption{\sys{} covers a broader range of accelerator designs and input modalities than prior simulators and can evaluate clusters that include emerging hardware without requiring per-device profiling.}
\label{tab:comparison}
\centering
\footnotesize
\setlength{\tabcolsep}{2pt}
\renewcommand{\arraystretch}{1.0}
\begin{tabular*}{\textwidth}{@{\extracolsep{\fill}}l *{7}{c}@{}}
\toprule
\textbf{Design dimension}
& \mbox{LLMCompass~\citep{LLMCompass}}
& \mbox{Splitwise~\citep{splitwise}}
& \mbox{MIST~\citep{Bambhaniya2025MIST}}
& \mbox{LSS 2.0~\citep{llmservingsim}}
& \mbox{Frontier~\citep{feng2026frontier}}
& \mbox{rLLM~\citep{liu2027rllm}}
& \mbox{\textbf{\sys{} (Ours)}} \\
\midrule
Input modalities
& Text & Text & Text & Text & Text & Text & Text, image, video, speech \\
\midrule
Device coverage/Measured \textsuperscript{a}
& 3/3 & 2/2 & 10/3 & 4/3 & 2/2 & 3/1 & 108/16 \\
Heterogeneous pools
& \xmark & \cmark & \cmark & \cmark & \cmark & -- & \cmark \\
Simulation from hardware specs
& \cmark & \xmark & \pmark & \xmark & \xmark & \cmark & \cmark \\
Adaptivity coverage to emerging hardware \textsuperscript{b}
& 1 & -- & 1 & 1 & -- & 1 & 5 \\
\bottomrule
\end{tabular*}
\par\vspace{2pt}
{\raggedright\footnotesize
\cmark{} supported, \pmark{} partial, \xmark{} unsupported, -- unverified.
\textsuperscript{a}Distinct accelerator models or designs reported as modeled/benchmarked on hardware. Each model counts once across chip counts and parallelism settings.
\textsuperscript{b}Counts refer to the examples listed here.
LLMCompass evaluates a DRAM-based accelerator, MIST evaluates Etched Sohu,
LSS~2.0 evaluates HBM2-PIM~\citep{hbmpim}, and rLLM evaluates H$^2$-LLM~\citep{li2025h2llm}.
\sys{} evaluates PIM~\citep{gu2025cent}, optical compute~\citep{hua2025pace}, an SRAM-based accelerator (LPX)~\citep{nvidia_groq_lpx}, 3D-stacked SRAM~\citep{wuu2022vcache}, and 3D-stacked DRAM~\citep{li2026_3ddram}.
\par}
\end{table*}

Large language models (LLMs) now power a wide range of agents ranging from chatbots~\cite{lmsys-chat} to coding agents~\cite{swebench}, while multimodal models are emerging to empower more, including computer-use agents acting on screenshots~\cite{OSWorld} and image or video generation from text prompts~\cite{zhou2025transfusion}.
In a chat session with LLM, users start reading as soon as the first token arrives, and the pace of subsequent tokens determines how quickly they can read on. 
In image generation, the user waits for the denoising steps to produce a finished image. 
For example, MLPerf sets targets of 450\,ms to the first token and 40\,ms per output token for one interactive LLM workload, but an end-to-end target of 20\,s per image generation for a diffusion model~\cite{mlperfloadgentargets}.
To meet diverse service level objectives (SLOs~\cite{distserve}) for different workloads while staying within cost and power budgets, it is now essential to jointly determine which accelerators to provision, how to interconnect them, and how to distribute workloads across the cluster.

The rise of diverse LLM inference accelerators has further complicated the design of an interconnected cluster.
Over the past three years, academic researchers have published more than 150 AI accelerator designs, and 48 vendors and startups have announced approximately 500 accelerators.
\textsuperscript{\ref{fn:accelerator-survey}} \Cref{fig:motivation:devices}
shows that the 108 types of accelerators in our survey\footnote{\label{fn:device-selection}We
include current devices with publicly available specifications that have reached
tape-out or have been introduced by their vendors.} vary widely in both peak
compute throughput and memory bandwidth.
Most existing evaluations either benchmark a single model or workload on one accelerator~\cite{flightllm,qiao2026tellme,microscopiq,qin2025picachu}, or analyze fixed, homogeneous clusters~\cite{plena,distserve,li2024distrifusion}. This raises an important question: are these accelerators truly leveraged to their full potential, and could their strategic placement within heterogeneous, interconnected clusters further enhance overall system performance?

To see where mixing accelerator types could help, we first examine how the
cost efficiency of homogeneous clusters changes as we raise the target for
\emph{interactivity}, measured in output tokens per second delivered to
each user during decode.
In a homogeneous cluster, the accelerator chosen to meet the interactivity target
must also run prefill. As the target rises, only devices with high memory
bandwidth can sustain the required decode rate, and these devices can be
costly to use for compute-intensive prefill. For example, the Cerebras
CS-3 has the high memory bandwidth to sustain fast decode~\cite{cerebras_disaggregation_gains},
but it pays more per input token for prefill than a
cluster that uses GPUs for that stage.
\Cref{fig:motivation:performance} shows how this trade-off plays out across
the homogeneous configurations we evaluate. At each interactivity target, we take the highest
estimated total tokens per dollar among all the homogeneous configurations in our survey that
meet the target. We call the boundary traced by these points the
\emph{homogeneity wall}.

A heterogeneous cluster can cross this wall by assigning different phases
or operations to different accelerator types. This lets the cluster use a
high-bandwidth device where it is needed to meet the interactivity target
and run the remaining work on more cost-efficient devices, limiting the
drop in tokens per dollar as the target rises. As shown in \cref{fig:motivation:clusters}, vendors have proposed such
designs at both granularities. For example, AWS and
Cerebras split execution by phase, running prefill on Trainium and
transferring the prompt's KV cache to the CS-3 for
decode~\cite{aws_cerebras_inference}. NVIDIA's Vera Rubin design splits
execution within decode, keeping attention on GPUs and transferring
activations to Groq LPX accelerators for feed-forward computation at each
decode step~\cite{nvidia_groq_lpx}. 

Designing a heterogeneous cluster then requires choosing both accelerator
types and how to divide work among them. This division determines which
data must move between devices, tying placement to network topology,
memory tiers, and serving settings such as KV offloading and concurrency. Even for a single model and workload, the choices in \cref{tab:design_space} could yield more than $10^{12}$ candidate configurations before feasibility checks. This design space raises a critical question: 
\begin{enumerate}[leftmargin=1em, label={}]
  \item \emph{How should a heterogeneous cluster be configured, and when does
  mixing accelerator types in a cluster improve end-to-end performance for agent serving?}
\end{enumerate}

Answering this question requires a simulator that can explore this design
space. In \cref{tab:comparison}, prior simulators~\cite{LLMCompass,splitwise,Bambhaniya2025MIST,llmservingsim,feng2026frontier,liu2027rllm}
cover few accelerators, and several require hardware profiles,
limiting their use for emerging designs.

We introduce \sys{}, a composable simulation framework for determining
when a new accelerator improves cluster-scale agent serving and where to
place it in the cluster. Starting from device and interconnect
specifications, \sys{} predicts end-to-end latency, throughput, power,
and cost for multi-turn workloads, allowing designers to evaluate an
accelerator before they can profile it. When kernel measurements are
available, \sys{} uses them to refine its predictions. For each candidate
cluster, \sys{} automatically explores parallelism, disaggregation,
hierarchical KV caching, and speculative decoding to identify which
combinations of hardware and serving strategy deliver the most tokens
per dollar at a target interactivity.

\begin{itemize}[topsep=5pt, partopsep=0pt, leftmargin=1em]
    \item We develop \sys{} to predict how accelerator choice and serving
    strategy jointly affect cluster-scale performance. We validated its
    simulated results against real deployments on 8 hardware platforms:
    NVIDIA and AMD GPUs, AWS Trainium, and Cerebras CS-3. Our cluster
    experiments include
    a deployment with 96 NVIDIA RTX PRO 6000 GPUs and heterogeneous
    configurations built from AMD MI300X and NVIDIA B200, RTX PRO 6000,
    and H200 nodes. Across the 697 homogeneous and heterogeneous runs
    in \cref{fig:fidelity-e2e}, \sys{} predicts output throughput
    with a mean absolute percentage error of 17\%.

    \item We characterize the \emph{homogeneity wall} and show that assigning prefill and decode to different accelerator types can raise the number of tokens served per dollar at a fixed interactivity. For Qwen3.8-Flash-Next on SWE-bench, the best heterogeneous configuration delivers $9.2\times$ as many total tokens per dollar as the best homogeneous configuration at the target of 1,500 tokens/s per user, as shown in \cref{fig:wall}a.

    \item We quantify the limitations of emerging technologies, such as processing-in-memory (PIM), optical computing, and emerging memory
    technologies (e.g. HBF), using \sys{}. 
    On the system level, PIM helps most when it executes expert FFNs during decode, where expert-weight reads normally saturates GPU memory bandwidth. 
    For optical accelerators, the
    benefit is restricted to prefill GEMMs, and the device-to-device link limits that benefit because each offloaded GEMM requires an activation round trip. Even with an ideal link and GEMMs being $1000\times$ faster than B200 GPU, deploying optical accelerators at most provides 25\% more tokens per dollar than GPU-only serving on SWE-bench for the Qwen 3.8 Flash model.
    
\end{itemize}

\section{Background and Motivation}
\label{sec:motivation}

\begin{table}[!t]
\centering
\caption{Design space of a serving cluster. PD: prefill--decode
disaggregation; AF: attention--FFN disaggregation; PIM: processing in
memory; HBF: high-bandwidth flash; TP, PP, DP, EP: tensor, pipeline,
data, and expert parallelism.}
\label{tab:design_space}
\small
\setlength{\tabcolsep}{2pt}
\renewcommand{\arraystretch}{1.15}
\begin{tabularx}{\columnwidth}{p{3.1cm} >{\raggedright\arraybackslash}X}
\toprule
\textbf{Parameter} & \textbf{Design Space} \\
\midrule
Device & 108 devices from 32 vendors \\
Emerging technology & PIM, optical, SRAM, 3D DRAM, HBF \\
Interconnect & PCIe, NVLink, xGMI, ICI, RoCE \\
Disaggregation & Colocated, PD, AF, PD+AF \\
Parallelism & TP, PP, DP, EP \\
KV offloading & None, host DRAM \\
Concurrency & 15 load levels \\
\bottomrule
\end{tabularx}
\end{table}

\begin{figure*}[t]
    \centering
    \captionsetup{font=small,skip=3pt}
    \captionsetup[subfigure]{font=footnotesize,skip=2pt}
    \begin{subfigure}[t]{0.420\textwidth}
        \centering
        \includegraphics[width=\linewidth]{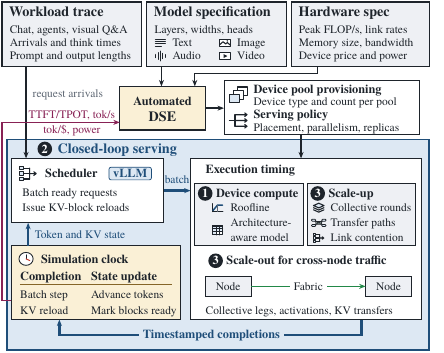}
        \caption{Simulation workflow.}
        \label{fig:sim_flow:workflow}
    \end{subfigure}\hfill
    \begin{subfigure}[t]{0.570\textwidth}
        \centering
        \resizebox{\linewidth}{!}{%
          \begin{tikzpicture}[x=1bp,y=1bp]
            \node[anchor=south west,inner sep=0pt] at (0,0)
              {\includegraphics{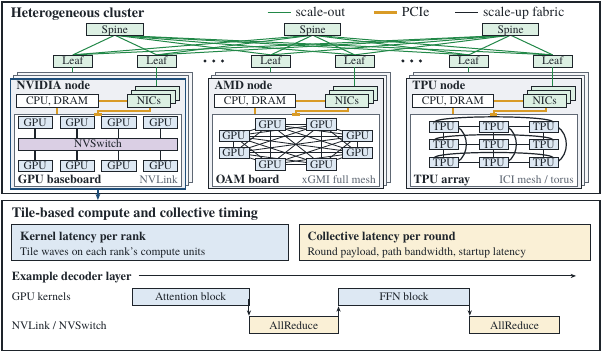}};
            \draw[overlay,->,draw=blue!45!black,densely dashed,line width=.65bp]
              (-73,87.8) -- (-11,87.8) -- (-4,67.4) -- (4,67.4);
          \end{tikzpicture}}
        \caption{Cluster topology and layer timing.}
        \label{fig:sim_flow:cluster}
    \end{subfigure}
    \caption{\sys{} overview.
    (a)~Automated design-space exploration (DSE) evaluates device pool provisioning and serving policies on the same workload, comparing latency, throughput, cost efficiency, and power. The device model \ding{182} (\S\ref{sec:system:analytical}) estimates the latency of local kernels. The serving loop \ding{183} (\S\ref{sec:system:serving}) processes step and transfer completions on a shared clock. The network model \ding{184} (\S\ref{sec:system:networking}) estimates the latency of collective rounds and accounts for contention when transfers share a link.
    (b)~An example: a heterogeneous cluster of NVIDIA, AMD, and TPU nodes, and the timing of one decoder layer, in which GPU kernels alternate with AllReduce collectives.}
    \label{fig:sim_flow}
\end{figure*}

\label{sec:cluster-design-space}

Designing a serving cluster requires choosing which accelerators to provision
and where to run each stage of the workload.
The cluster study in \cref{sec:codesign} starts from the devices available today, namely NVIDIA
and AMD GPUs, AWS Trainium~\cite{trainium}, and Cerebras CS-3~\cite{cerebras}, and then widens to
devices we cannot access, including announced ones such as Vera Rubin,
Groq LPX, and Maia~300.
As \cref{fig:motivation:devices} shows, these accelerators differ in compute
throughput and memory characteristics. \Cref{tab:design_space} summarizes the
memory, interconnect, and deployment choices that accompany device selection.
Model developers are also investing in custom silicon. OpenAI's Jalape\~no accelerator is designed
around its models, kernels, and serving requirements~\cite{openai_jalapeno}.
Anthropic has also announced plans to build an in-house chip design team
for Claude while still using a diversified hardware
stack~\cite{anthropic_custom_silicon}.

At the same time, we also see a rise on heterogeneous systems. Existing ones divide work across accelerators at different
granularities. AWS and Cerebras assign prefill to Trainium and
decode to CS-3~\cite{aws_cerebras_inference}. NVIDIA's Vera Rubin platform
combines HBM-equipped GPUs for attention with SRAM-based Groq LPX
accelerators for FFN~\cite{nvidia_groq_lpx}. However, these existing systems only explores a fraction of the possible heterogeneous combinations.

The workload and serving software jointly shape how much capacity each
stage needs. In Qwen2.5-Omni~\cite{qwen25omni}, a screenshot uses the
visual encoder, while a video with a soundtrack also uses the audio encoder.
Even at a fixed request rate, the mix of inputs affects whether a dedicated
encoder pool is worthwhile. NVIDIA Dynamo can cache visual embeddings to
skip repeated encoding and route requests to workers that already hold the
relevant KV blocks~\cite{dynamo_multimodal}. Together AI's ATLAS adapts
a draft model to live traffic so that the target model can verify several
proposed tokens in one pass. The benefit depends on how fast the hardware
runs the draft model and how many proposals the target
accepts~\cite{together_atlas}. These choices create a large
hardware--software co-design space: even for one workload, the serving
policy changes how much compute, memory, and interconnect bandwidth each
pool needs.

\section{\sys{} Implementation}
\label{sec:system}

\subsection{Overview}
\label{sec:system:overview}

As \cref{fig:sim_flow} shows, \sys{} is a serving simulator that
estimates the latency, throughput, cost, and power of a cluster running a
specified serving strategy. Four characteristics enable \sys{} to capture how
hardware and serving policies interact.
\textbf{(1)~Deployment coverage.}
\sys{} models both homogeneous and heterogeneous clusters, with a separate
parallelism plan for each device pool. It supports colocated serving, splits
by phases (prefill and decode) or by layer or and even sublayer (e.g., attention and
FFN running on different device pools), and combinations of these splits.
\textbf{(2)~Two levels of modeling fidelity.}
The \emph{Architecture-aware model} captures how an architecture family executes each operator and can learn coefficients specifically designed for the devices we can measure.
\emph{Roofline} needs only datasheet rates and evaluates future devices
across a large design space.
\textbf{(3)~Closed-loop measurements.}
The simulation must track when multi-turn sessions complete in order to accurately manage the inflow of serving requests. This approach, known as closed-loop measurement, ensures that resource contention and batching behavior realistically reflect real-world serving dynamics~\cite{park2026servetwin}.
\textbf{(4)~Network communication.}
\sys{} models each pool's interconnect topology and accounts for
contention when collectives (e.g. activations, and KV transfers) share links.

\subsection{Device Compute Modeling}
\label{sec:system:analytical}
\begin{figure}[t]
    \centering
    \captionsetup{font=small,skip=3pt}
    \includegraphics[width=\columnwidth]{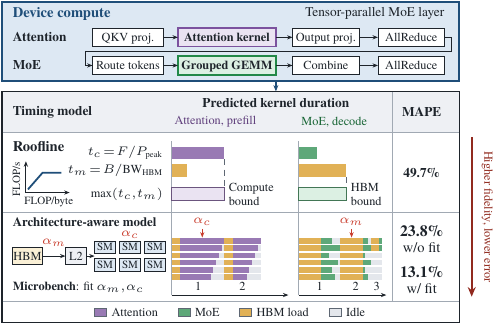}
    \caption{How Roofline and the architecture-aware model (GPU case) predict kernel duration
    on two kernels: attention in prefill (compute bound) and the
    grouped expert GEMM in decode (HBM bound). Roofline takes the
    longer of compute and HBM time. The architecture-aware model runs tiles in numbered
    waves on six streaming multiprocessors (SMs); $\alpha_c$ sets each tile's
    compute time and $\alpha_m$ each wave's HBM load time. Both
    coefficients can be fitted for higher accuracy. MAPE is the mean
    absolute percentage error on 721 held-out kernel measurements.}
    \label{fig:modeling_modes}
\end{figure}

For each batch produced by the scheduler, the analytical model estimates
the latency of the operators assigned to each device pool.
\Cref{fig:modeling_modes} shows the two models on an attention kernel and an
MoE grouped GEMM.
\emph{Roofline model} estimates compute time by dividing the operator's FLOP
count by peak compute throughput and memory access time by dividing the
bytes transferred by peak memory bandwidth. It uses the larger of the two
estimates as the operator latency.
\emph{Architecture-aware model} is more detailed and models how the compute units
inside a device architecture family execute the work. 
We develop architecture-aware performance models that closely match the behavior of GPUs, NPUs (systolic array-based), and wafer-scale spatial accelerators.

\Cref{fig:modeling_modes} shows how we fit parameters for a GPU architecture-aware model as an example.
The GPU model follows TileSight~\cite{tilesight} by assigning tiles to its
compute units, the streaming multiprocessors (SMs), in waves. If the final
wave has fewer tiles than SMs, it still lasts as long as its longest tile
while some SMs sit idle.
Once the GPU model assigns work to a wave, it estimates the time required
for matrix operations and HBM transfers. It translates
the remaining hardware overheads into two coefficients: a compute coefficient
$\alpha_c$ that scales the peak matrix throughput of an SM, and a
memory coefficient $\alpha_m$ that scales the peak HBM bandwidth.
The wafer-scale model uses a similar idea with cores as the compute units:
it allocates the cores among the layers by their work and weight size and
derives the interval at which the pipeline emits tokens.

The \emph{architecture-aware model} starts with default parameters inferred from device specifications (e.g. $\alpha_c$, and $\alpha_m$ in \Cref{fig:modeling_modes}), and employs a regression model to iteratively refine these parameters using data from real profiling runs. In the experiments of \Cref{sec:fidelity:component}, coefficients fitted using only a small number of kernels (e.g. GEMM and row-wise kernels alone) extrapolate well
to large operators such as attention, MoE, and kernels used in multimodal models.

\subsection{Serving Simulation}
\label{sec:system:serving}
\label{sec:system:partition}
\label{sec:system:closedloop}

\paragraph{Deployment.}
\sys{} partitions the model into units, each a contiguous set of layers or
sublayers, split between layers, between attention and FFN, or within
sparse attention. Existing simulators restrict which layers go where and
how strategies combine~\cite{feng2026frontier,llmservingsim}; \sys{}
lets any number and mix of units be grouped on pools of different device
types. Prefill and decode may run on separate placements joined by a KV
hand-off. Within a pool, the parallelism plan sets each device's work
and collectives, and a placement can be replicated.

\paragraph{Closed-loop measurements.}
In a serving system, a request can join the next batch only if its data
is ready when the scheduler forms the batch. For example, if a request's
KV blocks reside in host memory, the request is eligible only after the
blocks have been reloaded onto the device. A slower host-to-device link
can delay the reload past the scheduling decision, forcing the request to
wait for a later batch. Replaying the batch sequence recorded on the
faster link would miss this queueing delay.
\sys{} closes this loop~\cite{park2026servetwin} by modeling when batches and KV transfers
complete on the target hardware and updating the scheduler's state at
each simulated completion time. When the scheduler forms the next batch,
it uses the updated token counts and KV-block availability to select
eligible requests. \sys{} supports the schedulers used by
vLLM~\cite{vllmV1} and vLLM-Omni~\cite{yin2026vllmomni}. It also
models speculative decoding and the cost of its drafter.

For each batch the selected scheduler forms, \sys{} uses the per-request token
counts to estimate compute time and tracks KV transfers separately,
timing host--device transfers with the PCIe model.
For multi-turn sessions, a simulated reply determines when the client
can submit its next turn, subject to think time and concurrency limits.

\subsection{Network Communication Modeling}
\label{sec:system:networking}

\sys{} translates each batch's communication requirements into completion
times for the serving simulator. It estimates the duration of an isolated
collective from its algorithm and topology, and tracks transfers on shared
links when traffic overlaps. Both modes cover the scale-up interconnect
within a node or rack (PCIe, NVLink, xGMI, or ICI) and the scale-out
fabric between nodes (leaf--spine RoCE).

\paragraph{Collective timing.}
For each collective, the compute model supplies the operation, message
size, and parallel group. \sys{} uses the group's placement to determine
which of the interconnects in \Cref{fig:sim_flow:cluster} it spans: an
NVSwitch fabric, an xGMI mesh, or a TPU ICI mesh or torus that can span
hosts. The network model estimates transfer times from the bytes moved,
effective bandwidth, and startup overhead. Each round finishes when its
slowest transfer completes. Measured parameters refine
these estimates where available. For an unmeasured cluster, the model
can use configured link rates and delays, with a leaf--spine topology for
scale-out.

\paragraph{Shared-link execution.}
\sys{} represents a transfer as a byte count and an ordered path of
directed links. It can decompose a collective into dependent rounds of
concurrent transfers and route them alongside activations, KV hand-offs,
and offload traffic. After its path delay, each transfer draws bandwidth
from every link it traverses. When the active transfers change, \sys{}
updates their remaining bytes and recomputes max--min fair rates. Thus a
KV hand-off sharing an uplink with a pipeline activation can delay the
activation. The serving simulator uses its completion time
to determine when the next pipeline stage can start.

\section{Simulation Fidelity}
\label{sec:fidelity}
\label{sec:eval:validation}

We evaluate how accurately \sys{} models components and predicts
end-to-end serving performance. In \cref{sec:fidelity:component}, we compare
compute, network, and scheduling predictions with measurements. In
\cref{sec:fidelity:e2e}, we compare predicted and measured latency and
throughput on vLLM and vLLM-Omni deployments from a single GPU to
a 96-GPU cluster. These experiments cover LLMs, hybrid LLMs, vision-language
models, diffusion models, and an omni model.

\subsection{Experimental Setup}
\label{sec:eval:setup}

For each measured run, we replay the same requests with the same engine
settings and device placement, running the scheduler of
vLLM~\cite{vllmV1} or vLLM-Omni~\cite{yin2026vllmomni}, as the model
requires, on the simulator's clock. The hardware comprises NVIDIA RTX
PRO 6000, H200, B200, and B300 GPUs, AMD MI300X and MI355X GPUs, AWS
Trainium (Trn1), and Cerebras CS-3, from a single device to a 96-GPU
cluster of 12 RTX PRO 6000 nodes on RoCE. In total, we measure nearly
1{,}000 serving runs. The workloads are single-turn
chat, multi-turn agent sessions, and multimodal requests. The language
models are DeepSeek-V4.1-Flash~\cite{deepseek_v41_flash_model},
GLM-5.3~\cite{glm53_model}, Beam-1.0~\cite{beam_501b_model},
Muse-Spark-Open~\cite{muse_spark_open_model}, and the Qwen3.8
family~\cite{qwen38family}, and the multimodal models are
Qwen3-VL~\cite{qwen3vlreport}, Qwen-Image-2.1~\cite{qwenimage21card},
MAGI-2 Preview~\cite{magi2card}, and Qwen3-Omni~\cite{qwen3omnireport}.
The agent sessions come from SWE-bench~\cite{swebench},
Terminal-Bench~\cite{merrill2026terminal}, OSWorld~\cite{OSWorld}, and
deep research, and the multimodal requests from
VisionArena~\cite{visionarena}, DiffusionDB~\cite{diffusiondb}, and
Daily-Omni~\cite{dailyomni}. We report
time to first token (TTFT), time per output token (TPOT), and output
throughput, and summarize prediction error as mean absolute percentage
error (MAPE) against the measurements. For diffusion models, we
instead report time per denoising step and images or videos per unit
time, and for speech output also time to first audio and real-time
factor. The baselines are a plain
roofline~\cite{roofline} with datasheet rates,
LLMCompass~\cite{LLMCompass}, Uni3Sim~\cite{yang2026uni3sim},
ASTRA-sim~\cite{won2023astrasim2}, and
LLMServingSim~\cite{llmservingsim}.

\subsection{Component Fidelity}
\label{sec:fidelity:component}

\begin{figure}[t]
  \centering
  \captionsetup[subfigure]{font=footnotesize,skip=1pt}
  \includegraphics[width=\columnwidth]{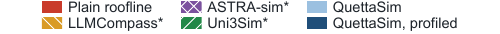}\par\nointerlineskip
  \begin{subfigure}[t]{0.6161\columnwidth}
    \includegraphics[width=\linewidth]{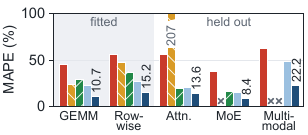}
    \caption{Compute kernels}
  \end{subfigure}%
  \begin{subfigure}[t]{0.3839\columnwidth}
    \includegraphics[width=\linewidth]{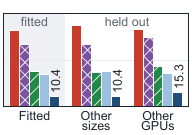}
    \caption{Network collectives}
  \end{subfigure}
  \caption{Timing error (MAPE) for (a) kernels and (b) collectives on
  RTX PRO 6000, H200, and B200 GPUs. 
  \sys{} profiled means we use a fitted architecture-aware model
  on the shaded groups (fitted) and test it on the remaining groups with the
  same parameters (held out). Simulators marked * are scored only on the cases they
  support; $\times$ means they support none in that group.}
  \label{fig:fidelity-cost}
\end{figure}

\paragraph{Compute and network models.}
\label{sec:fidelity:compute}
\label{sec:fidelity:network}
We fit the compute model on GEMM and row-wise kernels from RTX PRO
6000, H200, and B200 and test it on 721 attention, MoE, and multimodal
kernel measurements. We fit the network model on collectives within one
node at four message sizes and test it on 12{,}978 measurements at
other message sizes and on other GPUs, up to 32 GPUs across four nodes.
No test measurement is used for fitting.
\Cref{tab:fidelity:devices} reports kernel and collective timing errors for each GPU type.

\emph{Compute results.} As shown in \Cref{fig:fidelity-cost}a, \sys{}
with profiling has 13.6\% error on attention kernels, 8.4\% on MoE
kernels, and 22.2\% on multimodal kernels. The corresponding errors without
profiling are 20.9\%, 15.0\%, and 48.7\%. 
\sys{} leverage the architecture-aware model mentioned in \Cref{sec:system:analytical}, and fit only on GEMM and row-wise kernels, the fitted model carries over to kernels on the held-out set. 
The other simulators lack such a model for most of these
kernels. LLMCompass builds attention from separate matrix-multiplication
and softmax operators and has no fused attention kernel; it has 207\%
error on the attention cases it supports. Uni3Sim has 19.7\% error on
attention and 16.4\% on the MoE kernels it covers. Its detailed model
is available only on H200, for BF16 GEMM and grouped-query attention;
on B200 and RTX PRO 6000 it allows only a datasheet roofline.

\emph{Network results.} Profiling the network model in \Cref{sec:system:networking} cuts collective timing error from
37.3\% to 10.4\% on other message sizes and from 35.1\% to 15.3\% on
other GPUs. On other GPUs, the plain roofline gives 82.6\% error.
ASTRA-sim and Uni3Sim give 74.0\% and 42.8\% on the cases each
supports. ASTRA-sim models each link by its bandwidth and latency and
has no notion of NCCL's~\cite{nccl} algorithm and protocol choices. Uni3Sim's
collective model always assumes a ring, also ignores the protocol, and
uses constants anchored on H200. \sys{} instead follows the algorithm
that NCCL selects for each collective and fits the effective bandwidth
and startup overhead of each interconnect. \Cref{tab:fidelity:network} breaks down RTX PRO 6000 collective errors by socket and node placement.

\paragraph{Closed-loop scheduling.}
\label{sec:fidelity:scheduler}
\begin{figure}[t]
  \centering
  \captionsetup[subfigure]{font=footnotesize,skip=1pt}
  \includegraphics[width=\columnwidth]{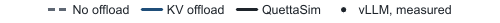}\par\nointerlineskip
  \begin{subfigure}[t]{0.5000\columnwidth}
    \includegraphics[width=\linewidth]{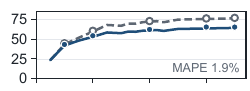}
    \caption{Running requests}
  \end{subfigure}%
  \begin{subfigure}[t]{0.5000\columnwidth}
    \includegraphics[width=\linewidth]{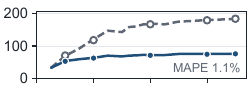}
    \caption{Tokens per step}
  \end{subfigure}
  \par\vspace{1pt}
  \begin{subfigure}[t]{0.5040\columnwidth}
    \includegraphics[width=\linewidth]{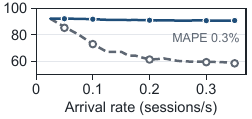}
    \caption{Prefix hit rate (\%)}
  \end{subfigure}%
  \begin{subfigure}[t]{0.4960\columnwidth}
    \includegraphics[width=\linewidth]{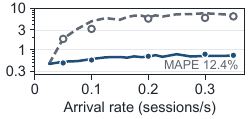}
    \caption{p95 TTFT (s)}
  \end{subfigure}
  \caption{Closed-loop replay of terminal-agent sessions on Qwen3.8-Flash-Next
  with TP8 on one RTX PRO 6000 node. Lines show \sys{} predictions at 16
  arrival rates and markers show vLLM measurements at five of them. Each
  panel reports MAPE over all measured points.}
  \label{fig:fidelity-scheduler}
\end{figure}

We replay 150 Terminal-Bench~\cite{merrill2026terminal} sessions at five arrival rates from
0.05 to 0.35 sessions/s, with and without a 384\,GiB host KV cache.
For each returning session, \sys{} adds the recorded think time to
the simulated completion time of the previous response. A slower
response therefore delays the next turn and changes which requests
are ready for the next batch.

Across all ten comparisons in \Cref{fig:fidelity-scheduler}a, \sys{}
predicts the average number of running requests with 1.9\% MAPE. It also
captures how much work vLLM schedules at each step. Each batch includes
output tokens from running requests and prompt tokens that miss the
prefix cache. In \Cref{fig:fidelity-scheduler}b,c, prediction errors for
tokens per step and prefix hit rate are 1.1\% and 0.3\% MAPE.
At 0.35 sessions/s, offloading the KV cache raises the hit
rate from 59\% to 91\% and reduces the batch from 184 to 76 tokens per step.

Tail latency is harder to predict than average batch load, because it
accumulates the errors of both the scheduler and the timing models.
In \Cref{fig:fidelity-scheduler}d, \sys{} predicts p95 TTFT with 12.4\%
MAPE: 5.4\% with offload and 19.4\% without.
\Cref{tab:fidelity:scheduler} gives the measured and simulated values at all five measured arrival rates.

\paragraph{Serving mechanisms and timing accuracy.}
A simulator must model each serving mechanism and time it
accurately. On the four-GPU Qwen3.8-27B deployment in \cref{tab:fidelity-ladder} with separate
prefill and decode engines, TP2, and host KV offload, closed-loop
scheduling cuts throughput error from 1077\% to 32\%, and the
compute and network models cut TTFT and TPOT errors from 40\% and
57\% to 10\% and 8\%.

\subsection{End-to-End Fidelity}
\label{sec:fidelity:e2e}
\label{sec:fidelity:single-device}

\begin{figure*}[t]
  \centering
  \includegraphics[width=\textwidth]{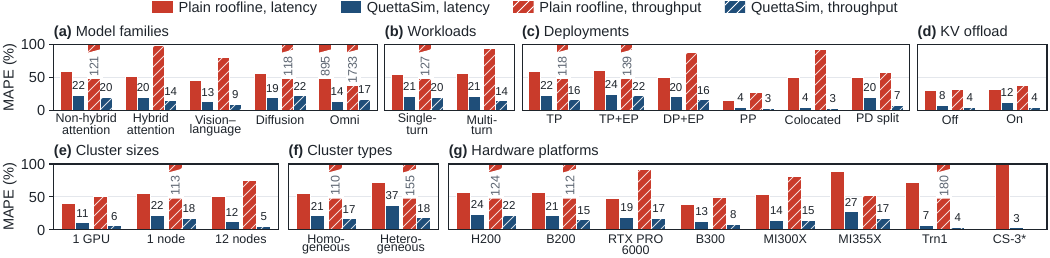}
  \caption{Serving latency and throughput MAPE across seven groupings of the runs.
  Blue bars show the profiled \sys{} error, printed above each bar, and
  red bars show the plain roofline error. Hatched bars are throughput.
  A bar above 100\% is cut and labeled with its value. *CS-3 runs
  the MoE layer of a single transformer block. Empty entries have no
  corresponding result.}
  \label{fig:fidelity-e2e}
  \label{fig:fidelity-single-device}
\end{figure*}

We test serving from a single GPU to a 96-GPU cluster.
\Cref{fig:fidelity-e2e} covers 14 models in five families, 11
workloads (four single-turn, four multi-turn, and three multimodal),
eight hardware platforms, and more than 750 measured runs. A run is
one deployment at one load level, and the 633 single-node runs alone
replay 1.48 million requests. We compare \sys{} with a plain roofline
using the same scheduler.

\paragraph{Deployment scale.}
\label{sec:fidelity:single-node}
\label{sec:fidelity:cross-node}
\sys{} stays accurate as the deployment grows from 1 GPU to 96.
Its latency error is 11\% on one GPU, 22\% on an eight-GPU node, and
12\% on 12 nodes, and its throughput error is 6\%, 18\%, and 5\%.
The roofline has 40\% to 56\% latency error and 51\% to 113\%
throughput error on the same runs. The single-node group has the
largest error and is also the broadest: it holds 633 runs of four
models across TP, EP, DP, and PP layouts, whereas the 12-node group
holds eight runs of Qwen3.8-2.4T. On the 12 nodes, latency error is
4.5\% when prefill and decode are colocated and 20.0\% when they are
split. \sys{} also ranks deployments correctly. Among the four measured
96-GPU deployments in \Cref{tab:fidelity-cross-node}, it orders
throughput and TPOT as the measurements do at 192 sessions, and the
deployment it selects, two prefill and two decode engines, has the
highest measured throughput and the lowest measured TPOT.

Mixing GPU types is the hardest case. When prefill and decode use
different GPU types, latency error rises from 21.1\% to 37.0\%, while
throughput error barely changes (17.0\% to 18.3\%). The roofline has
72.6\% and 154.7\% on these runs. For cross-cluster pairs, we measure prefill
and decode on their respective GPUs and model the KV hand-off over a
400\,Gb/s link. \Cref{tab:fidelity-stitched} checks this procedure against
live RoCE transfers between two RTX PRO 6000 nodes.

\paragraph{Model and workload coverage.}
Accuracy holds across model families and workloads. For the five
families, \sys{}'s latency error is 13\% to 22\% and its
throughput error is 9\% to 22\%. The roofline has at least 45\%
latency error and 80\% throughput error for every family, and over
800\% for the omni model. Single- and multi-turn workloads have about
21\% latency error and 20.0\% and 14.2\% throughput error.

\paragraph{Hardware coverage.}
Accuracy also holds across hardware. H200, B200, and RTX PRO 6000
have both single-GPU and single-node runs; their latency error is
19.0\% to 23.5\% and their throughput error is 15.1\% to 22.0\%.
For the single-device checks, \Cref{tab:single-gpu} compares measured and predicted TTFT and TPOT on B300 and MI300X. Across B300, MI300X, MI355X, and
Trn1, latency error is 7.1\% to 27.3\% and decode-rate error is 3.9\%
to 17.3\%. The roofline has 38.0\% to 89.3\% latency error and 48.6\%
to 180.3\% decode-rate error on these four platforms. On Cerebras
CS-3, the timing error for one Qwen3.5-35B-A3B MoE layer is 3.2\%,
against 99.8\% for the roofline.

\begin{figure}[t]
  \centering
  \captionsetup[subfigure]{font=footnotesize,skip=1pt}
  \includegraphics[width=\columnwidth]{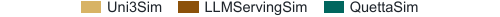}\par\nointerlineskip
  \begin{subfigure}[t]{0.5510\columnwidth}
    \includegraphics[width=\linewidth]{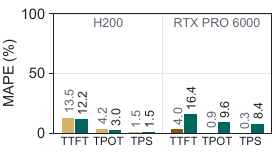}
    \caption{Single-turn}
  \end{subfigure}%
  \begin{subfigure}[t]{0.4490\columnwidth}
    \includegraphics[width=\linewidth]{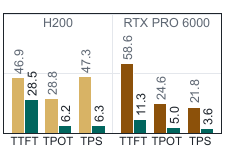}
    \caption{Multi-turn}
  \end{subfigure}
  \caption{Prediction errors on matched single- and multi-turn runs.
  \sys{} is compared with Uni3Sim on H200 and with LLMServingSim on RTX
  PRO 6000. TPS is output throughput in tokens per second.}
  \label{fig:fidelity-simulators}
\end{figure}

\paragraph{Comparison with other simulators.}
\label{sec:fidelity:simulators}
Uni3Sim and LLMServingSim support only a subset of the deployments
in \Cref{fig:fidelity-e2e}, so \Cref{fig:fidelity-simulators} uses
the runs each supports.

On single-turn requests, \sys{} matches Uni3Sim and is less accurate
than LLMServingSim. On H200, \sys{} and Uni3Sim have 12.2\% and
13.5\% TTFT error, 3.0\% and 4.2\% TPOT error, and the same 1.5\%
throughput error. On RTX PRO 6000, LLMServingSim has 0.9\% TPOT error
against 9.6\% for \sys{}, because its step-time tables were profiled
on these same models, engine, and GPU.

On multi-turn sessions, \sys{} is more accurate than both. Its TPOT
error is 6.2\% on H200 and 5.0\% on RTX PRO 6000, against 28.8\% for
Uni3Sim and 24.6\% for LLMServingSim. On H200, throughput error is 6.3\% for \sys{} and 47.3\% for Uni3Sim.
On RTX PRO 6000, the corresponding errors are 3.6\% and 21.8\%. Uni3Sim's multi-turn replay (AgentX)
models only GPU time and, unlike its single-turn path, has no per-step
host time for scheduling, submission, and wake-up. It thus
underestimates TPOT in every H200 run. As shown in
\Cref{sec:fidelity:component}, its kernel and collective models are
less accurate than \sys{}'s. LLMServingSim has no analytical
timing model: it looks up every step time in tables that its profiler
measures in eager mode and extrapolates beyond the profiled batch
sizes. On RTX PRO 6000, it
overestimates TPOT at 8 sessions and underestimates at 32 and 64.

\section{Crossing the Homogeneity Wall}
\label{sec:codesign}
\label{sec:eval:case1}
\label{sec:eval:case2}

This section applies \sys{} to two design questions: 
\begin{itemize}
    \item Under what conditions does a heterogeneous cluster outperform a homogeneous one?
    \item How much additional benefit can devices that are not yet available provide?
\end{itemize}
 The configurations
that \sys{} selects guide how such clusters are deployed. We evaluate
both questions against the homogeneity wall introduced in
\Cref{sec:intro}. In \cref{sec:codesign:wall}, we characterize the wall for existing
devices and identify when heterogeneous
deployments cross it. We then quantify how far announced accelerators
extend the heterogeneous frontier in \cref{sec:codesign:future}, derive
upper bounds on the gains of emerging technologies in
\cref{sec:codesign:emerging}, and test whether these findings
extend to multimodal models in \cref{sec:codesign:multimodal}.

\subsection{When Can Heterogeneous Deployments Cross the Homogeneity Wall?}
\label{sec:codesign:wall}
\label{sec:codesign:break}
\begin{observation}
Compared with heterogeneous clusters, homogeneous clusters are limited
in the interactivity and cost efficiency they can achieve. We call
this limit the \emph{homogeneity wall}. For example, for
Qwen3.8-Flash-Next at 1,500 tokens/s per user, the best heterogeneous
cluster delivers $9.2\times$ the total tokens per dollar when compared to the best
homogeneous one.
\end{observation}

\begin{figure}[t]
  \centering
  \captionsetup[subfigure]{font=footnotesize,skip=1pt}
  \includegraphics[width=\columnwidth]{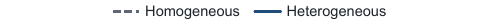}\par\nointerlineskip
  \begin{subfigure}[t]{0.5312\columnwidth}
    \includegraphics[width=\linewidth]{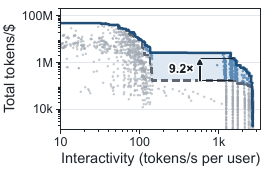}
    \caption{Qwen3.8, SWE-bench}
  \end{subfigure}%
  \begin{subfigure}[t]{0.4688\columnwidth}
    \includegraphics[width=\linewidth]{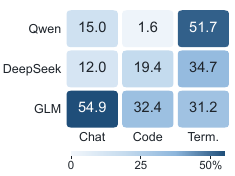}
    \caption{Gain (\%)}
  \end{subfigure}
  \caption{\textbf{The homogeneity wall and the gain from heterogeneous
  devices.} (a) Gray dots are the homogeneous configurations, and their
  frontier is the homogeneity wall. Blue dots and the shaded area mark
  where heterogeneous configurations lie above it, and the arrow marks
  the gain. (b) Gain in total tokens per dollar, averaged over
  interactivity targets.}
  \label{fig:wall}
\end{figure}

\Cref{fig:wall}a compares the homogeneous and heterogeneous
cost-efficiency frontiers of Qwen3.8-Flash-Next~\cite{qwen38_flash_next_model} on SWE-bench. The
search covers 16 existing devices (six NVIDIA GPUs, six AMD GPUs, three
AWS Trainium generations, and Cerebras CS-3), each simulated with the architecture-aware model described in \cref{sec:system:analytical}. A deployment runs the
whole model in one pool, or disaggregates prefill and decode (PD) or
attention and FFN (AF) into multiple pools. The homogeneous frontier
uses one device type for all pools, and the heterogeneous frontier
selects one for each pool. Each frontier gives the highest total
tokens per dollar, counting input and output tokens, at each
\emph{interactivity} (per-user output tokens per second, computed from median TPOT).

The frontiers separate at high interactivity. At 1,500 tokens/s
per user or more, the best measured homogeneous configuration delivers
164,000 total tokens per dollar, and the best heterogeneous
one delivers 1.51 million, $9.2\times$ as many.

\Cref{fig:wall}b shows that this observation holds across models and
workloads.
In every one of the nine combinations of three models and three
workloads, heterogeneous deployments cross the homogeneous frontier.
Over the interactivity range that all nine cover, they raise total
tokens per dollar by 28.1\% on average and by up to 54.9\%. The
terminal agent gains 39.2\%, more than twice the 17.8\% of the coding
agent.

\label{sec:codesign:why}
\paragraph{Why the wall exists.}
The wall exists because the two phases favor different devices. We
exclude AF below and focus on the cost of each phase under
PD, since AF does not extend the frontier in our search. The decode
pool sets the interactivity and, with it, the number of requests the
cluster serves. The prefill pool serves the input tokens of these
requests, and its rent adds to the cluster's cost. A cheaper
prefill pool therefore raises total tokens per dollar at the same
interactivity.

\begin{figure}[t]
  \centering
  \captionsetup[subfigure]{font=footnotesize,skip=1pt}
  \includegraphics[width=\columnwidth]{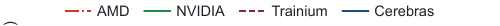}\par\nointerlineskip
  \begin{subfigure}[t]{0.5193\columnwidth}
    \includegraphics[width=\linewidth]{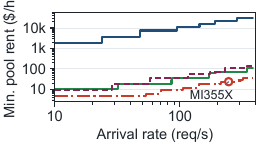}
    \caption{Prefill}
  \end{subfigure}%
  \begin{subfigure}[t]{0.4807\columnwidth}
    \includegraphics[width=\linewidth]{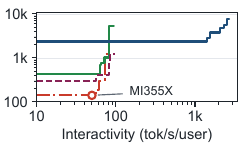}
    \caption{Decode}
  \end{subfigure}
  \caption{\textbf{The cheapest device changes with the phase and the
  interactivity target.} Each curve is the cheapest pool of one
  device family. (a) Prefill rent as the arrival rate grows. (b) Decode
  rent at 200 requests/s as the interactivity target grows. A curve stops where the
  family can go no faster.}
  \label{fig:stage-choice}
\end{figure}

\Cref{fig:stage-choice} shows that the optimal device type changes for different phases. In \Cref{fig:stage-choice}b, only Cerebras sustains decode
beyond about 100 tokens/s per user, yet in \Cref{fig:stage-choice}a it
is the most expensive device for prefill by orders of magnitude.
The same mismatch holds below that rate: NVIDIA GPUs are more cost efficient than
Trainium for prefill at high load, whereas Trainium is cheaper than
NVIDIA GPUs for decode at every interactivity target. The most cost efficient
device also changes within a vendor: the cheapest AMD decode pool
switches from MI355X to MI300X as the target rises.

This mismatch arises because the two phases compute differently.
Prefill processes all input tokens of a request in parallel, so a
cheap device suffices, whereas decode generates tokens one at a time,
so interactivity depends on how fast the device runs each step. A
homogeneous cluster must choose one device for both phases, and a
heterogeneous cluster assigns each phase to the device that suits it.

\subsection{Can Future Accelerators Raise the Interactivity Ceiling?}
\label{sec:codesign:future}

\begin{observation}
Future accelerators raise the heterogeneous frontier and extend its
interactivity ceiling. For Qwen3.8-Flash-Next, the frontier rises by
$9.1\times$ at 1,000 tokens/s per user, and the ceiling moves from 2,677
to 4,862 tokens/s per user.
\end{observation}

\Cref{sec:codesign:wall} searched the devices available today. We now
widen the search to devices from vendors we cannot access and to devices that are not yet available but have been announced.
Because
these devices cannot be measured, \sys{} models all of them with
roofline models built from published specifications. The 16 devices of
\Cref{sec:codesign:wall} are searched again under these models, and
their homogeneous and heterogeneous frontiers serve as baselines. The
future frontier takes the best pairing at each interactivity across PD,
AF, and their combination.

\begin{figure}[t]
  \centering
  \includegraphics[width=\columnwidth]{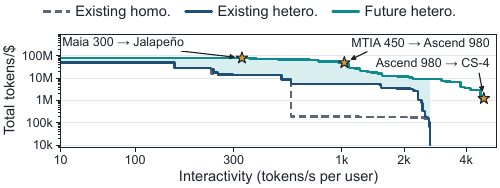}
  \caption{\textbf{Existing and projected serving frontiers.}
  Frontiers of Qwen3.8-Flash-Next on SWE-bench under roofline models. Two are the homogeneous and heterogeneous
  frontiers of the 16 existing devices; the third is the heterogeneous
  frontier after adding devices we cannot access, including announced
  ones. The horizontal axis is linear up to 100
  tokens/s per user and logarithmic above it. Stars mark selected
  points, labeled by their prefill and decode devices.}
  \label{fig:future-frontiers}
\end{figure}

\Cref{fig:future-frontiers} compares the three frontiers for
Qwen3.8-Flash-Next on SWE-bench. At 1,000 tokens/s per user, the existing
heterogeneous frontier delivers 5.39 million total tokens per dollar.
The future frontier delivers 49.0 million at the same interactivity
($9.1\times$), with MTIA~450 serving prefill and Ascend~980 serving
decode. The future frontier also raises the interactivity ceiling from
2,677 to 4,862 tokens/s per user, where Ascend~980 serves prefill and 24
CS-4 wafers serve decode. Future accelerators thus improve both the cost
efficiency and the reach of heterogeneous deployments.

These gains come from PD pairings: splitting attention and FFN does
not contribute to the future frontier. The gain has the same cause as
in \Cref{sec:codesign:wall}. Prefill and decode compute differently, and
future accelerators improve the two phases separately. Along the
frontier, prefill stays on the devices that serve it at the lowest cost,
mostly Maia~300 and MTIA~450 and 500, while decode moves to faster
devices as the interactivity target rises: Jalape\~no at low
interactivity, Ascend~980 near 1,000 tokens/s per user, and CS-4 above
3,000 (stars in \Cref{fig:future-frontiers}).

\subsection{When Do Emerging Technologies Improve Serving Efficiency?}
\label{sec:codesign:emerging}
\paragraph{PIM.}
Processing-in-memory (PIM) places compute units close to stored data
so that operations such as multiply--accumulates can run where the
weights reside.
To investigate the impact of PIM, we adapt a CXL-attached PIM
design~\cite{gu2025cent} that combines near-bank units modeled on
SK hynix's GDDR6-AiM~\cite{lee2022gddr6aim} with near-memory logic for operations such as
softmax. We compare PIM-only serving with heterogeneous GPU--PIM
configurations that offload selected phases or operators to PIM.
During prefill, each weight is reused across many prompt tokens,
favoring the GPU's higher compute throughput.

\begin{figure}[t]
  \centering
  \captionsetup[subfigure]{font=footnotesize,skip=1pt}
  \includegraphics[width=\columnwidth]{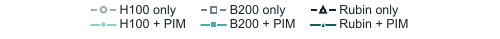}\par\nointerlineskip
  \begin{subfigure}[t]{0.3698\columnwidth}
    \includegraphics[width=\linewidth]{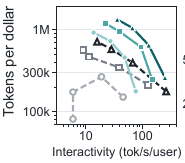}
    \caption{Qwen3.8}
  \end{subfigure}%
  \begin{subfigure}[t]{0.3199\columnwidth}
    \includegraphics[width=\linewidth]{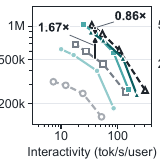}
    \caption{DeepSeek-V4.1}
  \end{subfigure}%
  \begin{subfigure}[t]{0.3103\columnwidth}
    \includegraphics[width=\linewidth]{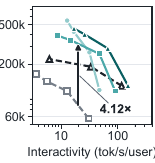}
    \caption{GLM-5.3}
  \end{subfigure}
  \caption{Pareto frontiers for cost efficiency and interactivity
across the GPU--PIM configurations evaluated. The search selects decode
expert FFNs for offload to PIM across all GPU types. For Qwen and
DeepSeek, offloading yields the largest gains on the bandwidth-limited
H100. Rubin's higher memory bandwidth reduces the benefit, and DeepSeek
achieves higher cost efficiency on Rubin alone. }
  \label{fig:pim-placement}
\end{figure}

Recent models, including the three we evaluate (Qwen3.8-Flash-Next,
DeepSeek-V4.1-Flash, and GLM-5.3), use sparse attention to reduce
KV-cache reads during decode. At long context lengths, sparse attention
reads only a subset of the cached keys and values. These selective reads
reduce the time the GPU spends fetching KV data. Offloading attention
to PIM therefore offers less opportunity to reduce latency and still
requires communication over CXL. Decode expert FFNs offer little weight
reuse when only a few tokens are routed to each expert, making them a
good fit for computation near the memory banks that hold their weights.
As \cref{fig:pim-placement} shows, only one of the placements we evaluate
improves tokens per dollar over GPU-only serving. It offloads decode
expert FFNs to PIM and keeps the remaining work on GPUs. These results
lead to the following observation.

\begin{observation}
Among the placements we evaluate for a heterogeneous GPU--PIM cluster,
the most cost-efficient runs expert FFNs on PIM during decode and keeps
prefill and the remaining decode operations on GPUs. This placement helps
most when expert-weight reads make GPU memory bandwidth the bottleneck
during decode. For GLM-5.3 on B200 GPUs, it delivers about $4\times$ as
many tokens per dollar as GPU-only serving.
\end{observation}

\paragraph{Optical compute.}
Optical computing uses light to perform arithmetic. For example,
Lightelligence's PACE accelerator uses a photonic circuit to perform
multiply--accumulate operations in parallel, enabling low-latency matrix
multiplication~\cite{hua2025pace}. Because the optical accelerator we model
supports only linear operations, we use it as a GPU coprocessor. The GPU
offloads selected GEMMs to the accelerator and executes nonlinear operations
and the remaining model computation locally.

\begin{figure}[t]
  \centering
  \captionsetup[subfigure]{font=footnotesize,skip=1pt}
  \includegraphics[width=\columnwidth]{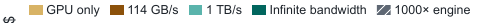}\par\nointerlineskip
  \begin{subfigure}[t]{0.3615\columnwidth}
    \includegraphics[width=\linewidth]{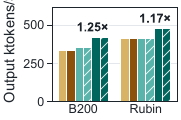}
    \caption{Qwen3.8}
  \end{subfigure}%
  \begin{subfigure}[t]{0.3192\columnwidth}
    \includegraphics[width=\linewidth]{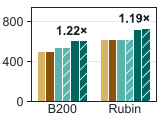}
    \caption{DeepSeek-V4.1}
  \end{subfigure}%
  \begin{subfigure}[t]{0.3192\columnwidth}
    \includegraphics[width=\linewidth]{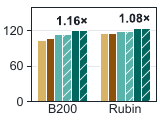}
    \caption{GLM-5.3}
  \end{subfigure}
  \caption{Effect of offloading GEMMs to an optical accelerator, with PCIe Gen6 (114\,GB/s), an NVLink~5-class link (1\,TB/s), or an ideal link. Each bar gives the maximum output tokens per dollar among the simulated SWE-bench loads in \Cref{fig:optical-full-curves} that meet the P90 interactivity target of 60 tokens/s per user.
Offload bars without hatching use a $10\times$ engine. Even with infinite communication bandwidth, optical accelerator (assuming 1000x more FLOPs) improves cost efficiency by at most 25\% over GPU-only serving.}
  \label{fig:optical-link}
\end{figure}

Decode is memory-bandwidth-bound in our configurations, so running GEMMs
faster on the optical accelerator does little to shorten a decode step.
Prefill offers more scope for acceleration, but each offloaded GEMM
requires the GPU to send input activations to the accelerator and receive its
outputs. For the long prompts common in agentic workloads, activation
tensors can reach gigabytes in size. Transferring them can take longer
than executing the GEMM, making the GPU--accelerator link the bottleneck.
\Cref{fig:optical-link} shows how optical accelerators can perform in a heterogeneous cluster across a range
of different interconnect assumptions, including an idealized case with unlimited interconnect bandwidth
and optical GEMMs that run $1000\times$ as fast as on the GPU under the same power budget.

\begin{observation}
Optical offload improves prefill latency when the time saved on a GEMM
exceeds the time needed to transfer its inputs and outputs. On SWE-bench,
Qwen3.8-Flash-Next on B200 shows the largest gain. With an ideal
interconnect link, optical core achieves at most $1.25\times$ the cost
efficiency of GPU-only serving.
\end{observation}

\paragraph{Stacked DRAM and HBF.}
We evaluate two changes to Rubin's memory system. The first replaces
HBM4 with DRAM layers bonded directly to the GPU die, providing a wide
interface between compute and memory~\cite{mo2026deepstack}. For the
cost comparison, we model 4--12 layers at 35\,GB per layer, with
bandwidth varying by stack height. A separate capacity sweep holds
bandwidth at 64\,TB/s and varies capacity from 175 to 560\,GB per GPU.
The second design uses high-bandwidth flash (HBF) as a dedicated weight
tier~\cite{wu2026memexplorer}, freeing HBM4 space for the KV cache.
Four 512\,GB flash stacks per GPU supply weights at an aggregate 6.1
or 12.3\,TB/s, compared with 22\,TB/s for standard Rubin HBM4.

\begin{figure}[t]
  \centering
  \captionsetup[subfigure]{font=footnotesize,skip=2pt}
  \begin{subfigure}[t]{.50\columnwidth}
    \includegraphics[width=\linewidth]{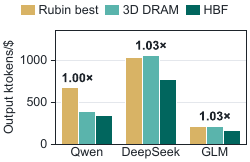}
    \caption{Cost efficiency}\label{fig:stack3d-cost}
  \end{subfigure}\hfill
  \begin{subfigure}[t]{.49\columnwidth}
    \includegraphics[width=\linewidth]{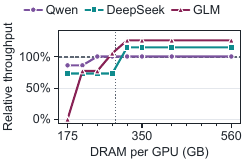}
    \caption{DRAM capacity}\label{fig:stack3d-height}
  \end{subfigure}
  \caption{Memory choices on Rubin for SWE-bench at a P90 target of
  20 tokens/s per user. DeepSeek and GLM gain tokens per dollar with
  stacked DRAM (a). Both still gain throughput beyond Rubin's 288\,GB
  of HBM4 (dotted line in b), where Qwen has already plateaued.
  In (b), 100\% is the best tensor-parallel throughput on standard Rubin. For sweeps ending above the target,
  including DeepSeek's, we use the last observed point.
  \Cref{fig:stack3d-full-curves} shows the cost-efficiency curves.}
  \label{fig:stack3d-overview}
\end{figure}

\Cref{fig:stack3d-cost} compares output tokens per dollar with the best
HBM4-only Rubin layout for each model. HBF falls below that baseline
for all three models. \Cref{fig:stack3d-height} isolates the effect of
stacked DRAM capacity on throughput at fixed bandwidth. Qwen's active KV cache fits at
245\,GB per GPU. DeepSeek needs 315\,GB to fit its weights and KV cache
with two-way tensor parallelism. At that capacity, GLM can retain
reusable prefixes across requests, avoiding the prefill work needed to
rebuild evicted entries. Beyond these thresholds, the same layouts
serve the same working sets at the same 64\,TB/s, so throughput plateaus.

\begin{observation}
Across the SWE-bench load sweeps, stacked DRAM delivers up to 15\%
more output tokens per dollar than the best HBM4-only Rubin layout,
for DeepSeek at about 123 tokens/s per user (\Cref{fig:stack3d-full-curves}).
At the 20 tokens/s per user target, throughput plateaus at 245\,GB per
GPU for Qwen and 315\,GB for DeepSeek and GLM (\Cref{fig:stack3d-height}).
\end{observation}

\subsection{When Does Heterogeneity Pay Off for Multimodal Inference?}
\label{sec:codesign:multimodal}

\begin{observation}
Heterogeneous deployments dominate homogeneous ones for multimodal
models, because the stages of a model differ in their computation and
no single device type is efficient for all of them. For example, at a
mean end-to-end latency of 1.5\,s, the heterogeneous deployment of Ming
delivers $22.0\times$ the output per dollar of the homogeneous one.
\end{observation}

\begin{figure}[t]
  \centering
  \captionsetup[subfigure]{font=footnotesize,skip=1pt}
  \includegraphics[width=\columnwidth]{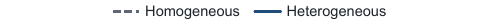}\par\nointerlineskip
  \begin{subfigure}[t]{0.3317\columnwidth}
    \includegraphics[width=\linewidth]{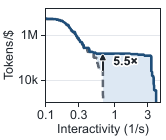}
    \caption{Qwen3-VL}
  \end{subfigure}%
  \begin{subfigure}[t]{0.3357\columnwidth}
    \includegraphics[width=\linewidth]{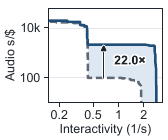}
    \caption{Ming-omni}
  \end{subfigure}%
  \begin{subfigure}[t]{0.3326\columnwidth}
    \includegraphics[width=\linewidth]{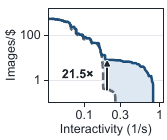}
    \caption{HunyuanImage}
  \end{subfigure}
  \caption{\textbf{Homogeneous and heterogeneous frontiers for three
  multimodal models.} The arrow marks the gain at a mean end-to-end
  latency of 1.5\,s in (a) and (b) and 5\,s in (c).}
  \label{fig:mm-frontiers}
\end{figure}

\Cref{fig:mm-frontiers} compares three tasks: visual question
answering on VisionArena~\cite{visionarena} with
Qwen3-VL~\cite{qwen3vlreport}, spoken responses on
Daily-Omni~\cite{dailyomni} with Ming~\cite{mingflashomni2}, and
text-to-image generation on VidProM~\cite{wang2024vidprom} prompts with
HunyuanImage~3.0~\cite{cao2025hunyuanimage3}. As in LLM serving, we measure interactivity, defined
here as the reciprocal of the mean end-to-end latency of a request.
For each task, \sys{} searches 16 device types for the highest output
per dollar at each interactivity. The homogeneous search uses one
device type for all stages, and the heterogeneous search selects a
device type for each stage.

At a mean end-to-end latency of 1.5\,s, the heterogeneous deployment
delivers $5.5\times$ the output per dollar for Qwen3-VL and
$22.0\times$ for Ming. At 5\,s, it delivers $21.5\times$ for
HunyuanImage. For Qwen3-VL, the best homogeneous deployment runs every
stage on MI300X, while the heterogeneous deployment runs encoding and
prefill on MI355X and decode on the fastest decode device (CS-3). For
Ming and HunyuanImage, the best homogeneous deployment requires that
device at every stage, while the heterogeneous deployment uses it only
for the Talker and for reasoning. The heterogeneous deployment also
reaches interactivity that no homogeneous deployment can: its lowest
latency is 0.25\,s against 0.79\,s for Qwen3-VL, 0.36\,s against
0.51\,s for Ming, and 1.2\,s against 3.8\,s for HunyuanImage.

The reason is that a multimodal model is a pipeline of networks with
different computational characteristics. In each model, one stage
generates a long sequence autoregressively: text decode in Qwen3-VL,
the Talker in Ming, and reasoning in HunyuanImage. The other stages,
including encoding, prefill, and denoising, process their tokens in
parallel. The device that is fastest at autoregressive generation is
neither the fastest nor the most cost-efficient at the parallel
stages. A homogeneous deployment must therefore sacrifice either
latency at the autoregressive stage or cost efficiency at the parallel
stages. A heterogeneous deployment removes this trade-off by assigning
each stage to the device that suits it, and so achieves both higher
output per dollar and lower latency.

\section{Related Work}
\label{sec:relatedwork}

\paragraph{Serving simulators and performance models.}
\sys{} combines a serving simulator with analytical compute and network
models to help design serving clusters.
Prior simulators differ in how they obtain the duration of each
execution step.
Profile-based
simulators~\cite{vidur,lin2024apex,feng2026frontier,xu2026aiconfigurator,llmservingsim,rajib2026agentservesim,agrawal2026revati,da2026llmemu}
read or fit operator times from measurements of the target device. They are
accurate on the devices they profile, but a device that does not yet
exist cannot be profiled. Analytical-model-based simulators need no
measurement of the target device. Roofline-based
ones~\cite{guhathakurta2027blis,yao2026kernelsightlm,park2026servetwin,bambhaniya2024genz,davies2025liminal,Bambhaniya2025MIST,bian2026tokensimv3,liu2027rllm}
apply to any device, but their first-order estimates do not capture how
a kernel executes on it.
Others (Uni3Sim~\cite{uni3sim,yang2026uni3sim}, LLMCompass~\cite{LLMCompass},
TileSight~\cite{tilesight}, DeepStack~\cite{mo2026deepstack}, and
more~\cite{lee2025neusight,zhang2026pipeweave,wang2026foresight}) develop
more detailed models of this execution, but each targets one hardware
organization:
LLMCompass targets systolic-array designs, DeepStack 3D-stacked
accelerators, and the others GPUs, and Uni3Sim covers GPUs and NPUs. For
communication, network
simulators~\cite{won2023astrasim2,wang2025simai,sit2026ultrasim} apply
their own collective algorithms or simulate the cluster network packet
by packet. Finally, all of these simulators evaluate
text models only.

\sys{} addresses these limitations together, because cluster design
needs both breadth and accuracy. It is analytical and
therefore evaluates devices that cannot be profiled. It models execution
at the kernel level without being confined to one hardware organization,
from GPUs to NPUs to wafer-scale engines. For
communication, it follows the algorithm and protocol that NCCL selects
for each collective. As summarized in \Cref{tab:comparison}, it also simulates image, video,
and speech models in addition to text.

\paragraph{Heterogeneous and disaggregated serving.}
Recent serving systems split inference across devices by
phase~\cite{distserve,splitwise}, by operator~\cite{megascaleinfer}, by
KV-cache state~\cite{mooncake,lmcache}, and by modality
stage~\cite{singh2025epd,dong2025hydrainfer,qiu2025modserve,yin2026vllmomni,yu2026crosstier}.
Each studies its own split on one accelerator type or on two GPUs from
the same vendor, so it remains unclear which split pays off on which
hardware. \sys{} answers this in
\Cref{sec:codesign:wall,sec:codesign:multimodal} by searching the
placement of phases, operators, and modality stages over 16 devices from
four vendors.

\section{Conclusion}
\label{sec:conclusion}

We present \sys{}, a simulator that integrates device, network, and serving models to evaluate both existing and emerging accelerators at cluster scale. Across 697 runs on deployments of up to 96 GPUs, \sys{} predicts output throughput with just 17\% error, outperforming all other state-of-the-art system-level simulators. 
Using \sys{}, we quantitatively demonstrate how future heterogeneous systems can significantly improve the cost efficiency of agent serving. For example, on Qwen3.8-Flash-Next evaluated with SWE-bench, the optimal heterogeneous configuration delivers $9.2\times$ more tokens per dollar than the best homogeneous setup at an interactivity target of 1,500 tokens/s per user. We also illustrate how \sys{} enables cluster design exploration, hardware validation, and a deeper understanding of the strengths and limitations of emerging hardware technologies.

\paragraph{Limitations.}
For devices we could not access, \sys{} relies on Roofline estimates
derived from published specifications. Prediction accuracy on these
devices remains unverified. Our PIM, optical, and stacked-memory
evaluations are limit studies, and their cost-efficiency estimates
depend on assumed hardware costs. Our fidelity measurements cover
deployments served by vLLM and vLLM-Omni, so accuracy under other
serving engines and their schedulers is not evaluated. The cost model
uses device prices and rental rates at the time of the search, and the
selected configurations can change as these prices change.

\paragraph{Future work.}
As these devices become available, we plan to benchmark them, validate
our projections, and use the measurements to refine the models. We also
plan to extend \sys{} to support additional serving mechanisms and study
how they interact with hardware placement in heterogeneous clusters. We
also plan to add power and energy models, so that the search can
optimize tokens per joule alongside tokens per dollar, and to validate
\sys{} on serving engines beyond vLLM.

\afterconclusion

\clearpage
\bibliographystyle{plain}

\begin{thebibliography}{10}

\bibitem{vidur}
Amey Agrawal, Nitin Kedia, Jayashree Mohan, Ashish Panwar, Nipun Kwatra,
  Bhargav~S Gulavani, Ramachandran Ramjee, and Alexey Tumanov.
\newblock Vidur: A large-scale simulation framework for {LLM} inference.
\newblock In {\em Proceedings of Machine Learning and Systems (MLSys)},
  volume~6, pages 351--366, 2024.

\bibitem{agrawal2026revati}
Amey Agrawal, Mayank Yadav, Sukrit Kumar, Anirudha Agrawal, Garv Ghai,
  Souradeep Bera, Elton Pinto, Sirish Gambhira, Mohammad Adain, Kasra Sohrab,
  et~al.
\newblock Revati: Transparent {GPU}-free time-warp emulation for {LLM} serving.
\newblock {\em arXiv preprint arXiv:2601.00397}, 2026.

\bibitem{trainium}
{Amazon Web Services}.
\newblock {AWS Trainium}.
\newblock \url{https://aws.amazon.com/ai/machine-learning/trainium/}, 2025.
\newblock Accessed: 2026-08-13.

\bibitem{aws_cerebras_inference}
{Amazon Web Services} and {Cerebras Systems}.
\newblock {AWS} and {Cerebras} collaboration aims to set a new standard for
  {AI} inference speed and performance in the cloud.
\newblock
  \url{https://press.aboutamazon.com/aws/2026/3/aws-and-cerebras-collaboration-aims-to-set-a-new-standard-for-ai-inference-speed-and-performance-in-the-cloud},
  March 2026.
\newblock Accessed: 2026-10-21.

\bibitem{motivation_extended_specs}
{AMD}, {NVIDIA}, and {FuriosaAI}.
\newblock {Additional Accelerator Specifications for the Motivation Figure}.
\newblock AMD Instinct specifications,
  \url{https://www.amd.com/en/products/specifications/accelerators.html};
  NVIDIA GPU specifications,
  \url{https://www.nvidia.com/en-us/data-center/a100/}; FuriosaAI RNGD,
  \url{https://developer.furiosa.ai/v2026.5.0b1/en/overview/rngd.html}, 2026.
\newblock Per-configuration source URLs and precision conventions retained in
  the figure CSV. Accessed: 2026-11-19.

\bibitem{qwen3vlreport}
Shuai Bai, Yuxuan Cai, Ruizhe Chen, Keqin Chen, Xionghui Chen, Zesen Cheng,
  Lianghao Deng, Wei Ding, Chang Gao, Chunjiang Ge, et~al.
\newblock {Qwen3-VL} technical report.
\newblock {\em arXiv preprint arXiv:2511.21631}, 2025.

\bibitem{bambhaniya2024genz}
Abhimanyu Bambhaniya, Ritik Raj, Geonhwa Jeong, Souvik Kundu, Sudarshan
  Srinivasan, Suvinay Subramanian, Midhilesh Elavazhagan, Madhu Kumar, and
  Tushar Krishna.
\newblock Demystifying {AI} platform design for distributed inference of
  next-generation {LLM} models.
\newblock {\em arXiv preprint arXiv:2406.01698}, 2024.

\bibitem{Bambhaniya2025MIST}
Abhimanyu~Rajeshkumar Bambhaniya, Hanjiang Wu, Suvinay Subramanian, Sudarshan
  Srinivasan, Souvik Kundu, Amir Yazdanbakhsh, Midhilesh Elavazhagan, Madhu
  Kumar, and Tushar Krishna.
\newblock Understanding and optimizing multi-stage {AI} inference pipelines.
\newblock {\em arXiv preprint arXiv:2504.09775}, 2025.

\bibitem{bian2026tokensimv3}
Zhuohang Bian, Songhan Huang, Zhuoran Li, Feiyang Wu, Chengkai Sheng, Teng Ma,
  Yun Liang, and Youwei Zhuo.
\newblock {TokenSimV3}: Full-stack simulation for agentic {LLM} serving and
  hardware-software co-design.
\newblock {\em arXiv preprint arXiv:2611.35704}, 2026.

\bibitem{cao2025hunyuanimage3}
Siyu Cao, Hangting Chen, Peng Chen, Yiji Cheng, et~al.
\newblock {HunyuanImage 3.0} technical report.
\newblock {\em arXiv preprint arXiv:2509.23951}, 2025.

\bibitem{cerebras_disaggregation_gains}
Sarah Chieng.
\newblock The {GPU} is being split in half.
\newblock Cerebras Blog.
  \url{https://www.cerebras.ai/blog/disaggregated-inference}, March 2026.
\newblock Accessed: 2026-11-19.

\bibitem{llmservingsim}
Jaehong Cho, Hyunmin Choi, Guseul Heo, and Jongse Park.
\newblock {LLMServingSim 2.0}: A unified simulator for heterogeneous and
  disaggregated {LLM} serving infrastructure.
\newblock In {\em 2026 IEEE International Symposium on Performance Analysis of
  Systems and Software (ISPASS)}, pages 1--14. IEEE, 2026.

\bibitem{visionarena}
Christopher Chou, Lisa Dunlap, Koki Mashita, Krishna Mandal, Trevor Darrell,
  Ion Stoica, Joseph~E Gonzalez, and Wei-Lin Chiang.
\newblock {VisionArena}: {230K} real world user-{VLM} conversations with
  preference labels.
\newblock In {\em 2025 IEEE/CVF Conference on Computer Vision and Pattern
  Recognition (CVPR)}, pages 3877--3887. IEEE, 2025.

\bibitem{da2026llmemu}
Wei Da and Evangelia Kalyvianaki.
\newblock {LLM-Emu}: Native runtime emulation of {LLM} inference via
  profile-driven sampling.
\newblock {\em arXiv preprint arXiv:2605.00616}, 2026.

\bibitem{davies2025liminal}
Michael Davies, Neal Crago, Karthikeyan Sankaralingam, and Christos Kozyrakis.
\newblock {LIMINAL}: Exploring the frontiers of {LLM} decode performance.
\newblock {\em arXiv preprint arXiv:2507.14397}, 2025.

\bibitem{deepseek_v41_flash_model}
{DeepSeek-AI}.
\newblock {DeepSeek-V4.1-Flash}: Model card.
\newblock \url{https://huggingface.co/deepseek-ai/DeepSeek-V4.1-Flash}, 2026.
\newblock Accessed: 2026-11-08.

\bibitem{dong2025hydrainfer}
Xianzhe Dong, Tongxuan Liu, Yuting Zeng, Liangyu Liu, Yang Liu, Siyu Wu, Yu~Wu,
  Hailong Yang, Ke~Zhang, and Jing Li.
\newblock {HydraInfer}: Hybrid disaggregated scheduling for multimodal large
  language model serving.
\newblock {\em arXiv preprint arXiv:2505.12658}, 2025.

\bibitem{feng2026frontier}
Yicheng Feng, Xin Tan, Yangtao Deng, Yimin Jiang, Yibo Zhu, and Hong Xu.
\newblock Frontier: Towards comprehensive and accurate {LLM} inference
  simulation.
\newblock {\em arXiv preprint arXiv:2605.21312}, 2026.

\bibitem{google_tpu_specs}
{Google Cloud}.
\newblock Understand {TPUs}.
\newblock \url{https://docs.cloud.google.com/docs/compute-area/tpus}, 2026.
\newblock Accessed: 2026-10-21.

\bibitem{gu2025cent}
Yufeng Gu, Alireza Khadem, Sumanth Umesh, Ning Liang, Xavier Servot, Onur
  Mutlu, Ravi Iyer, and Reetuparna Das.
\newblock {PIM} is all you need: A {CXL}-enabled {GPU}-free system for large
  language model inference.
\newblock In {\em Proceedings of the 30th ACM International Conference on
  Architectural Support for Programming Languages and Operating Systems, Volume
  2 (ASPLOS)}, pages 862--881, 2025.

\bibitem{guhathakurta2027blis}
Dipanwita Guhathakurta, Mert Toslali, Srinivasan Parthasarathy, Jing Chen,
  Michael Kalantar, Nicholas~A Masluk, Vishakha Ramani, Asser Tantawi, and
  Fabio Oliveira.
\newblock Simulate before you scale: High-fidelity {LLM} inference planning
  without {GPUs}.
\newblock {\em Proceedings of the ACM on Measurement and Analysis of Computing
  Systems}, 10(3):1--34, 2026.

\bibitem{hua2025pace}
Shiyue Hua, Erwan Divita, Shanshan Yu, Bo~Peng, Charles Roques-Carmes, Zhan Su,
  Zhang Chen, Yanfei Bai, Jinghui Zou, Yunpeng Zhu, et~al.
\newblock An integrated large-scale photonic accelerator with ultralow latency.
\newblock {\em Nature}, 640(8058):361--367, 2025.

\bibitem{mingflashomni2}
{inclusionAI}.
\newblock {Ming-flash-omni 2.0}: Model card.
\newblock \url{https://huggingface.co/inclusionAI/Ming-flash-omni-2.0}, 2026.
\newblock Accessed: 2026-12-08.

\bibitem{motivation_additional_specs}
{Intel}, {Amazon Web Services}, {Google Cloud}, {AMD}, and {NVIDIA}.
\newblock {Accelerator Specifications: Gaudi 2/3, Trainium 1/2, TPU v5e/v5p,
  MI325X, and RTX PRO 6000}.
\newblock Intel Gaudi 3 white paper,
  \url{https://www.intel.com/content/www/us/en/content-details/817486/intel-gaudi-3-ai-accelerator-white-paper.html};
  AWS Neuron architecture documentation,
  \url{https://awsdocs-neuron.readthedocs-hosted.com/en/latest/about-neuron/arch/neuron-hardware/trainium2.html};
  Google TPU documentation, \url{https://docs.cloud.google.com/tpu/docs/v5p};
  AMD MI325X,
  \url{https://www.amd.com/en/products/accelerators/instinct/mi300/mi325x.html};
  NVIDIA RTX PRO 6000,
  \url{https://www.nvidia.com/en-us/data-center/rtx-pro-6000-blackwell-server-edition/},
  2026.
\newblock Exact per-device source URLs are retained in the figure data.
  Accessed: 2026-11-19.

\bibitem{intel_sambanova_sc26}
{Intel Corporation}.
\newblock The case for {Intel GPU D270} in high-performance computing.
\newblock
  \url{https://www.intel.com/content/www/us/en/newsroom/news/data-center/why-intel-gpu-d270-belongs-in-the-hpc-conversation.html},
  November 2026.
\newblock Published November 16, 2026. Accessed: 2026-11-21.

\bibitem{swebench}
Carlos~E Jimenez, John Yang, Alexander Wettig, Shunyu Yao, Kexin Pei, Ofir
  Press, and Karthik Narasimhan.
\newblock {SWE-bench}: Can language models resolve real-world {GitHub} issues?
\newblock In {\em International Conference on Learning Representations (ICLR)},
  pages 54107--54157, 2024.

\bibitem{lee2022gddr6aim}
Seongju Lee, Kyuyoung Kim, Sanghoon Oh, et~al.
\newblock A 1ynm 1.25{V} 8{Gb}, 16{Gb}/s/pin {GDDR6}-based
  accelerator-in-memory supporting 1{TFLOPS} {MAC} operation and various
  activation functions for deep-learning applications.
\newblock In {\em 2022 IEEE International Solid-State Circuits Conference
  (ISSCC)}, volume~65, pages 1--3. IEEE, 2022.

\bibitem{lee2025neusight}
Seonho Lee, Amar Phanishayee, and Divya Mahajan.
\newblock Forecasting {GPU} performance for deep learning training and
  inference.
\newblock In {\em Proceedings of the 30th ACM International Conference on
  Architectural Support for Programming Languages and Operating Systems, Volume
  1 (ASPLOS)}, pages 493--508, 2025.

\bibitem{hbmpim}
Sukhan Lee, Shin-haeng Kang, Jaehoon Lee, Hyeonsu Kim, Eojin Lee, Seungwoo Seo,
  Hosang Yoon, Seungwon Lee, Kyounghwan Lim, Hyunsung Shin, et~al.
\newblock Hardware architecture and software stack for {PIM} based on
  commercial {DRAM} technology: Industrial product.
\newblock In {\em 2021 ACM/IEEE 48th Annual International Symposium on Computer
  Architecture (ISCA)}, pages 43--56. IEEE, 2021.

\bibitem{li2025h2llm}
Cong Li, Yihan Yin, Xintong Wu, Jingchen Zhu, Zhutianya Gao, Dimin Niu, Qiang
  Wu, Xin Si, Yuan Xie, Chen Zhang, and Guangyu Sun.
\newblock {H$^2$-LLM}: Hardware-dataflow co-exploration for heterogeneous
  hybrid-bonding-based low-batch {LLM} inference.
\newblock In {\em Proceedings of the 52nd Annual International Symposium on
  Computer Architecture (ISCA)}, pages 194--210, 2025.

\bibitem{li2026_3ddram}
Cong Li, Yihan Yin, Chenhao Xue, Zhao Wang, Fujun Bai, Yixin Guo, Xiping Jiang,
  Qiang Wu, Yuan Xie, and Guangyu Sun.
\newblock Hardware-software co-design for {3D-DRAM}-based {LLM} serving
  accelerator.
\newblock {\em arXiv preprint arXiv:2603.04797}, 2026.

\bibitem{li2024distrifusion}
Muyang Li, Tianle Cai, Jiaxin Cao, Qinsheng Zhang, Han Cai, Junjie Bai,
  Yangqing Jia, Kai Li, and Song Han.
\newblock {DistriFusion}: Distributed parallel inference for high-resolution
  diffusion models.
\newblock In {\em 2024 IEEE/CVF Conference on Computer Vision and Pattern
  Recognition (CVPR)}, pages 7183--7193. IEEE, 2024.

\bibitem{cerebras}
Sean Lie.
\newblock Inside the {Cerebras} wafer-scale cluster.
\newblock {\em IEEE Micro}, 44(3):49--57, 2024.

\bibitem{lin2024apex}
Yi-Chien Lin, Ronald Pineda, and Fanny~Nina Paravecino.
\newblock {APEX}: An extensible and dynamism-aware simulator for automated
  parallel execution in {LLM} serving.
\newblock {\em Journal of Parallel and Distributed Computing}, page 105350,
  2026.

\bibitem{liu2027rllm}
Shiyi Liu, Yiran Xia, Zhenhua Zhu, Chen Bai, Ceyu Xu, and Yuan Xie.
\newblock {rLLM}: A serving-aware simulation framework for realistic {LLM}
  hardware evaluation.
\newblock In {\em Proceedings of the 32nd ACM International Conference on
  Architectural Support for Programming Languages and Operating Systems, Volume
  1 (ASPLOS)}, pages 790--803, 2027.

\bibitem{lmcache}
Yuhan Liu, Yihua Cheng, Jiayi Yao, Yuwei An, Xiaokun Chen, Shaoting Feng,
  Yuyang Huang, Samuel Shen, Rui Zhang, Kuntai Du, and Junchen Jiang.
\newblock {LMCache}: An efficient {KV} cache layer for enterprise-scale {LLM}
  inference.
\newblock {\em arXiv preprint arXiv:2510.09665}, 2025.

\bibitem{merrill2026terminal}
Mike Merrill, Alexander Shaw, Nicholas Carlini, Boxuan Li, Harsh Raj, Ivan
  Bercovich, Lin Shi, Jeong Shin, Thomas Walshe, E~Kelly Buchanan, et~al.
\newblock {Terminal-Bench}: Benchmarking agents on hard, realistic tasks in
  command line interfaces.
\newblock In {\em International Conference on Learning Representations (ICLR)},
  pages 40903--40986, 2026.

\bibitem{muse_spark_open_model}
{Meta}.
\newblock {Muse Spark Open}.
\newblock \url{https://dev.meta.ai/models/muse-spark-open}, 2026.
\newblock Accessed: 2026-11-08.

\bibitem{mlperfloadgentargets}
{MLCommons}.
\newblock {MLPerf Inference}: {LoadGen} benchmark configuration.
\newblock
  \url{https://github.com/mlcommons/inference/blob/master/loadgen/mlperf.conf}.

\bibitem{tilesight}
Zhiwen Mo, Yu~Cheng, Lei Wang, Zhengju Tang, Lei Xu, Guoyu Li, Yuqi Dong,
  Lingxiao Ma, Yuqing Xia, Jilong Xue, et~al.
\newblock {TileSight}: A first-principles tile-centric analytical {GPU}
  performance model from cores to clusters.
\newblock {\em arXiv preprint arXiv:2607.22432}, 2026.

\bibitem{mo2026deepstack}
Zhiwen Mo, Guoyu Li, Hao~Mark Chen, Yu~Cheng, Zhengju Tang, Qianzhou Wang, Lei
  Wang, Shuang Liang, Lingxiao Ma, Xianqi Zhou, et~al.
\newblock {DeepStack}: Scalable and accurate design space exploration for
  distributed {3D}-stacked {AI} accelerators.
\newblock {\em arXiv preprint arXiv:2604.04750}, 2026.

\bibitem{dynamo_multimodal}
{NVIDIA}.
\newblock Multimodal model serving.
\newblock NVIDIA Dynamo Documentation.
  \url{https://docs.nvidia.com/dynamo/multimodal/overview}, 2026.

\bibitem{nccl}
{NVIDIA}.
\newblock {NVIDIA Collective Communications Library (NCCL)}.
\newblock \url{https://developer.nvidia.com/nccl}, 2026.
\newblock Accessed: 2026-12-08.

\bibitem{nvidia_groq_lpx}
{NVIDIA Corporation}.
\newblock Inside {NVIDIA Groq 3 LPX}: The low-latency inference accelerator for
  the {NVIDIA Vera Rubin} platform.
\newblock
  \url{https://developer.nvidia.com/blog/inside-nvidia-groq-3-lpx-the-low-latency-inference-accelerator-for-the-nvidia-vera-rubin-platform},
  March 2026.
\newblock Accessed: 2026-10-21.

\bibitem{nvidia_rubin_specs}
{NVIDIA Corporation}.
\newblock {NVIDIA HGX Platform}: Individual {Rubin GPU} specifications.
\newblock \url{https://www.nvidia.com/en-us/data-center/hgx/}, 2026.
\newblock Accessed: 2026-10-21.

\bibitem{openai_jalapeno}
{OpenAI}.
\newblock {OpenAI} and {Broadcom} unveil {LLM}-optimized inference chip.
\newblock
  \url{https://openai.com/index/openai-broadcom-jalapeno-inference-chip/}, June
  2026.
\newblock Accessed: 2026-10-21.

\bibitem{park2026servetwin}
Sungjoon Park, Changue Jung, Kyungno Joo, Mincheol Kang, Jaehyung Ahn, Sehwan
  Lee, and Sangjoon Kim.
\newblock {ServeTwin}: A benchmark-validated simulator for distributed {LLM}
  architecture exploration.
\newblock {\em arXiv preprint arXiv:2610.02732}, 2026.

\bibitem{splitwise}
Pratyush Patel, Esha Choukse, Chaojie Zhang, Aashaka Shah, {\'I}{\~n}igo Goiri,
  Saeed Maleki, and Ricardo Bianchini.
\newblock Splitwise: Efficient generative {LLM} inference using phase
  splitting.
\newblock In {\em 2024 ACM/IEEE 51st Annual International Symposium on Computer
  Architecture (ISCA)}, pages 118--132. IEEE, 2024.

\bibitem{qiao2026tellme}
Ye~Qiao, Zhiheng Chen, Yifan Zhang, Yian Wang, and Sitao Huang.
\newblock {TeLLMe}: An efficient end-to-end ternary {LLM} prefill and decode
  accelerator with table-lookup matmul on edge {FPGAs}.
\newblock In {\em Proceedings of the 2026 ACM/SIGDA International Symposium on
  Field Programmable Gate Arrays (FPGA)}, pages 247--257, 2026.

\bibitem{qin2025picachu}
Jiajun Qin, Tianhua Xia, Cheng Tan, Jeff Zhang, and Sai~Qian Zhang.
\newblock {PICACHU}: Plug-in {CGRA} handling upcoming nonlinear operations in
  {LLMs}.
\newblock In {\em Proceedings of the 30th ACM International Conference on
  Architectural Support for Programming Languages and Operating Systems, Volume
  2 (ASPLOS)}, pages 845--861, 2025.

\bibitem{mooncake}
Ruoyu Qin, Zheming Li, Weiran He, Jialei Cui, Feng Ren, Mingxing Zhang, Yongwei
  Wu, Weimin Zheng, and Xinran Xu.
\newblock Mooncake: Trading more storage for less computation {\textemdash} a
  {KVCache}-centric architecture for serving {LLM} chatbot.
\newblock In {\em 23rd USENIX Conference on File and Storage Technologies (FAST
  25)}, pages 155--170, 2025.

\bibitem{qiu2025modserve}
Haoran Qiu, Anish Biswas, Zihan Zhao, Jayashree Mohan, Alind Khare, Esha
  Choukse, {\'I}{\~n}igo Goiri, Zeyu Zhang, Haiying Shen, Chetan Bansal, et~al.
\newblock {ModServe}: Modality- and stage-aware resource disaggregation for
  scalable multimodal model serving.
\newblock In {\em Proceedings of the 2025 ACM Symposium on Cloud Computing
  (SoCC)}, pages 817--830, 2025.

\bibitem{qwenimage21card}
{Qwen Team}.
\newblock {Qwen-Image-2.1}.
\newblock \url{https://huggingface.co/Qwen/Qwen-Image-2.1}, 2026.

\bibitem{qwen38family}
{Qwen Team}.
\newblock {Qwen3.8}.
\newblock \url{https://github.com/QwenLM/Qwen3.8}, 2026.

\bibitem{qwen38_flash_next_model}
{Qwen Team}.
\newblock {Qwen3.8-Flash-Next}: Model card.
\newblock \url{https://huggingface.co/Qwen/Qwen3.8-Flash-Next}, 2026.
\newblock Accessed: 2026-11-08.

\bibitem{rajib2026agentservesim}
Rakibul~Hasan Rajib, Mengxin Zheng, and Qian Lou.
\newblock {AgentServeSim}: Serving-system simulation and policy search for
  {LLM} agent programs.
\newblock {\em arXiv preprint arXiv:2606.09613}, 2026.

\bibitem{microscopiq}
Akshat Ramachandran, Souvik Kundu, and Tushar Krishna.
\newblock {MicroScopiQ}: Accelerating foundational models through outlier-aware
  microscaling quantization.
\newblock In {\em Proceedings of the 52nd Annual International Symposium on
  Computer Architecture (ISCA)}, pages 1193--1209, 2025.

\bibitem{beam_501b_model}
{Reflection}.
\newblock {Beam-1.0-501B-A23B}: Model card.
\newblock \url{https://huggingface.co/reflection/Beam-1.0-501B-A23B}, 2026.
\newblock Accessed: 2026-11-08.

\bibitem{anthropic_custom_silicon}
{Reuters}.
\newblock {Anthropic} to build in-house chip design team for {Claude}, hire
  engineers.
\newblock
  \url{https://www.investing.com/news/stock-market-news/anthropic-to-build-inhouse-chip-design-team-for-claude-hire-engineers-4838219},
  2026.
\newblock Accessed November 9, 2026.

\bibitem{intel_sambanova_blueprint}
{SambaNova Systems}.
\newblock {SambaNova} and {Intel} announce blueprint for heterogeneous
  inference: {GPUs} for prefill, {SambaNova RDUs} for decode, and {Intel Xeon 6
  CPUs} for agentic tools.
\newblock
  \url{https://sambanova.ai/press/sambanova-announces-collaboration-with-intel-on-ai-solution},
  April 2026.
\newblock Press release, April 8, 2026. Accessed: 2026-11-19.

\bibitem{magi2card}
{Sand AI}.
\newblock {MAGI-2 Preview}.
\newblock \url{https://huggingface.co/sand-ai/MAGI-2-preview}, 2026.

\bibitem{inferencex_hardware}
{SemiAnalysis}.
\newblock {InferenceX}: Chip specifications and comparison.
\newblock \url{https://inferencex.semianalysis.com/gpu-specs}, 2026.
\newblock Accessed: 2026-10-21.

\bibitem{singh2025epd}
Gursimran Singh, Xinglu Wang, Yifan Hu, Timothy Tin~Long Yu, Linzi Xing, Wei
  Jiang, Zhefeng Wang, Xiaolong Bai, Yi~Li, Ying Xiong, Yong Zhang, and Zhenan
  Fan.
\newblock Efficiently serving large multimodal models using {EPD}
  disaggregation.
\newblock In {\em Proceedings of the 42nd International Conference on Machine
  Learning (ICML)}, volume 267 of {\em Proceedings of Machine Learning
  Research}, pages 55740--55756. PMLR, 2025.

\bibitem{sit2026ultrasim}
Man-Kit Sit, Matej Sandor, Yi-Chieh Wang, Guangming Sheng, Nick Lau, and Luo
  Mai.
\newblock {UltraSim}: Simulating large-scale {AI} clusters at packet level on
  {GPUs}.
\newblock {\em arXiv preprint arXiv:2612.00096}, 2026.

\bibitem{uni3sim}
{THU-NICS}.
\newblock {Uni3Sim}.
\newblock \url{https://github.com/thu-nics/uni3sim}, 2026.

\bibitem{together_atlas}
{Together AI}.
\newblock {AdapTive-LeArning Speculator System (ATLAS)}: A new paradigm in
  {LLM} inference via runtime-learning accelerators.
\newblock
  \url{https://www.together.ai/blog/adaptive-learning-speculator-system-atlas},
  2025.

\bibitem{vllmV1}
{vLLM Team}.
\newblock {vLLM V1}: A major upgrade to {vLLM}'s core architecture.
\newblock \url{https://vllm.ai/blog/2025-01-27-v1-alpha-release}, January 2025.

\bibitem{wang2024vidprom}
Wenhao Wang and Yi~Yang.
\newblock {VidProM}: A million-scale real prompt-gallery dataset for
  text-to-video diffusion models.
\newblock In {\em Advances in Neural Information Processing Systems (NeurIPS)},
  volume~37, 2024.

\bibitem{wang2025simai}
Xizheng Wang, Qingxu Li, Yichi Xu, Gang Lu, Dan Li, Li~Chen, Heyang Zhou,
  Linkang Zheng, Sen Zhang, Yikai Zhu, et~al.
\newblock {SimAI}: Unifying architecture design and performance tuning for
  large-scale large language model training with scalability and precision.
\newblock In {\em 22nd USENIX Symposium on Networked Systems Design and
  Implementation (NSDI 25)}, pages 541--558, 2025.

\bibitem{diffusiondb}
Zijie~J Wang, Evan Montoya, David Munechika, Haoyang Yang, Benjamin Hoover, and
  Duen~Horng Chau.
\newblock {DiffusionDB}: A large-scale prompt gallery dataset for text-to-image
  generative models.
\newblock In {\em Proceedings of the 61st Annual Meeting of the Association for
  Computational Linguistics (Volume 1: Long Papers)}, pages 893--911, 2023.

\bibitem{wang2026foresight}
Ziwen Wang, Qi~Luo, Kunlin Li, Changxi Liu, Dongsheng Wang, and Yun Chen.
\newblock Exploiting what {NVIDIA} profilers hide: Fast and accurate analytical
  {GPU} performance modeling.
\newblock {\em arXiv preprint arXiv:2611.13762}, 2026.

\bibitem{roofline}
Samuel Williams, Andrew Waterman, and David Patterson.
\newblock Roofline: An insightful visual performance model for multicore
  architectures.
\newblock {\em Communications of the ACM}, 52(4):65--76, 2009.

\bibitem{won2023astrasim2}
William Won, Taekyung Heo, Saeed Rashidi, Srinivas Sridharan, Sudarshan
  Srinivasan, and Tushar Krishna.
\newblock {ASTRA-sim2.0}: Modeling hierarchical networks and disaggregated
  systems for large-model training at scale.
\newblock In {\em 2023 IEEE International Symposium on Performance Analysis of
  Systems and Software (ISPASS)}, pages 283--294. IEEE, 2023.

\bibitem{wu2026memexplorer}
Haoran Wu, Zeyu Cao, Yao Lai, Binglei Lou, Jiayi Nie, Can Xiao, Timi Adeniran,
  Kevin Lau, Przemyslaw Forys, Kauser Johar, et~al.
\newblock {MemExplorer}: Navigating the heterogeneous memory design space for
  agentic inference {NPUs}.
\newblock {\em arXiv preprint arXiv:2604.16007}, 2026.

\bibitem{plena}
Haoran Wu, Can Xiao, Jiayi Nie, Xuan Guo, Binglei Lou, Jeffrey~TH Wong, Zhiwen
  Mo, Cheng Zhang, Przemyslaw Forys, Chengyang Ai, et~al.
\newblock Combating the memory walls: Optimization pathways for long-context
  agentic {LLM} inference.
\newblock In {\em 2026 ACM/IEEE 53rd Annual International Symposium on Computer
  Architecture (ISCA)}, pages 100--115. IEEE, 2026.

\bibitem{wuu2022vcache}
John Wuu, Rahul Agarwal, Michael Ciraula, Carl Dietz, Brett Johnson, Dave
  Johnson, Russell Schreiber, Raja Swaminathan, Will Walker, and Samuel
  Naffziger.
\newblock {3D V-Cache}: The implementation of a hybrid-bonded {64MB} stacked
  cache for a {7nm x86-64 CPU}.
\newblock In {\em 2022 IEEE International Solid-State Circuits Conference
  (ISSCC)}, volume~65, pages 428--429. IEEE, 2022.

\bibitem{OSWorld}
Tianbao Xie, Danyang Zhang, Jixuan Chen, Xiaochuan Li, Siheng Zhao, Ruisheng
  Cao, Toh~J Hua, Zhoujun Cheng, Dongchan Shin, Fangyu Lei, et~al.
\newblock {OSWorld}: Benchmarking multimodal agents for open-ended tasks in
  real computer environments.
\newblock In {\em Advances in Neural Information Processing Systems},
  volume~37, pages 52040--52094, 2024.

\bibitem{qwen25omni}
Jin Xu, Zhifang Guo, Jinzheng He, Hangrui Hu, Ting He, Shuai Bai, Keqin Chen,
  Jialin Wang, Yang Fan, Kai Dang, Bin Zhang, Xiong Wang, Yunfei Chu, and
  Junyang Lin.
\newblock {Qwen2.5-Omni} technical report.
\newblock {\em arXiv preprint arXiv:2503.20215}, 2025.

\bibitem{qwen3omnireport}
Jin Xu, Zhifang Guo, Hangrui Hu, Yunfei Chu, Xiong Wang, Jinzheng He, Yuxuan
  Wang, Xian Shi, Ting He, Xinfa Zhu, et~al.
\newblock {Qwen3-Omni} technical report.
\newblock {\em arXiv preprint arXiv:2509.17765}, 2025.

\bibitem{xu2026aiconfigurator}
Tianhao Xu, Yiming Liu, Xianglong Lu, Yijia Zhao, Xuting Zhou, Aichen Feng,
  Yiyi Chen, Yi~Shen, Qin Zhou, Xumeng Chen, et~al.
\newblock {AIConfigurator}: Lightning-fast configuration optimization for
  multi-framework {LLM} serving.
\newblock {\em arXiv preprint arXiv:2601.06288}, 2026.

\bibitem{yang2026uni3sim}
Xinhao Yang, Yu~Zhu, Yukun Xue, Zhaoshi Li, Xiuhong Li, Baodong Wu, Wen Li,
  Qiuli Mao, Boxun Li, Xiaoming Chen, et~al.
\newblock When kernel meets system: Chip-to-system modeling across {AI}
  hardware for {LLM} serving.
\newblock {\em IEEE Computer Architecture Letters}, pages 1--4, 2026.

\bibitem{yao2026kernelsightlm}
Xiteng Yao, Taeho Kim, Hengzhi Pei, Xinle Liu, Kyle Ulrich, Leonard Lausen,
  Ashish Khetan, Xiang Song, George Karypis, and Martin Herbordt.
\newblock {KernelSight-LM}: A kernel-level {LLM} inference simulator.
\newblock {\em arXiv preprint arXiv:2606.28565}, 2026.

\bibitem{yin2026vllmomni}
Peiqi Yin, Jiangyun Zhu, Han Gao, Chenguang Zheng, Yongxiang Huang, Taichang
  Zhou, Ruirui Yang, Weizhi Liu, Weiqing Chen, Canlin Guo, et~al.
\newblock {vLLM-Omni}: Fully disaggregated serving for any-to-any multimodal
  models.
\newblock {\em arXiv preprint arXiv:2602.02204}, 2026.

\bibitem{yu2026crosstier}
Donglin Yu.
\newblock Cost-efficient multimodal {LLM} inference via cross-tier {GPU}
  heterogeneity.
\newblock {\em arXiv preprint arXiv:2603.12707}, 2026.

\bibitem{glm53_model}
{Z.ai}.
\newblock {GLM-5.3}: Model card.
\newblock \url{https://huggingface.co/zai-org/GLM-5.3}, 2026.
\newblock Accessed: 2026-11-08.

\bibitem{flightllm}
Shulin Zeng, Jun Liu, Guohao Dai, Xinhao Yang, Tianyu Fu, Hongyi Wang, Wenheng
  Ma, Hanbo Sun, Shiyao Li, Zixiao Huang, et~al.
\newblock {FlightLLM}: Efficient large language model inference with a complete
  mapping flow on {FPGAs}.
\newblock In {\em Proceedings of the 2024 ACM/SIGDA International Symposium on
  Field Programmable Gate Arrays (FPGA)}, pages 223--234, 2024.

\bibitem{LLMCompass}
Hengrui Zhang, August Ning, Rohan~Baskar Prabhakar, and David Wentzlaff.
\newblock {LLMCompass}: Enabling efficient hardware design for large language
  model inference.
\newblock In {\em 2024 ACM/IEEE 51st Annual International Symposium on Computer
  Architecture (ISCA)}, pages 1080--1096. IEEE, 2024.

\bibitem{zhang2026pipeweave}
Kaixuan Zhang, Yunfan Cui, Shuhao Zhang, Chutong Ding, Shiyou Qian, Luping
  Wang, Jian Cao, Guangtao Xue, Cheng Huang, Guodong Yang, and Liping Zhang.
\newblock {PipeWeave}: Synergizing analytical and learning models for unified
  {GPU} performance prediction.
\newblock In {\em 2026 ACM/IEEE 53rd Annual International Symposium on Computer
  Architecture (ISCA)}, pages 1734--1749, 2026.

\bibitem{lmsys-chat}
Lianmin Zheng, Wei-Lin Chiang, Ying Sheng, Tianle Li, Siyuan Zhuang, Zhanghao
  Wu, Yonghao Zhuang, Zhuohan Li, Zi~Lin, Eric Xing, et~al.
\newblock {LMSYS-Chat-1M}: A large-scale real-world {LLM} conversation dataset.
\newblock In {\em International Conference on Learning Representations (ICLR)},
  pages 22225--22257, 2024.

\bibitem{distserve}
Yinmin Zhong, Shengyu Liu, Junda Chen, Jianbo Hu, Yibo Zhu, Xuanzhe Liu, Xin
  Jin, and Hao Zhang.
\newblock {DistServe}: Disaggregating prefill and decoding for
  goodput-optimized large language model serving.
\newblock {\em arXiv preprint arXiv:2401.09670}, 2024.

\bibitem{zhou2025transfusion}
Chunting Zhou, Lili Yu, Arun Babu, Kushal Tirumala, Michihiro Yasunaga, Leonid
  Shamis, Jacob Kahn, Xuezhe Ma, Luke Zettlemoyer, and Omer Levy.
\newblock Transfusion: Predict the next token and diffuse images with one
  multi-modal model.
\newblock In {\em International Conference on Learning Representations (ICLR)},
  pages 6446--6469, 2025.

\bibitem{dailyomni}
Ziwei Zhou, Rui Wang, Zuxuan Wu, and Yu-Gang Jiang.
\newblock {Daily-Omni}: Towards audio-visual reasoning with temporal alignment
  across modalities.
\newblock {\em arXiv preprint arXiv:2505.17862}, 2025.

\bibitem{megascaleinfer}
Ruidong Zhu, Ziheng Jiang, Chao Jin, Peng Wu, Cesar~A Stuardo, Dongyang Wang,
  Xinlei Zhang, Huaping Zhou, Haoran Wei, Yang Cheng, et~al.
\newblock {MegaScale-Infer}: Efficient mixture-of-experts model serving with
  disaggregated expert parallelism.
\newblock In {\em Proceedings of the ACM SIGCOMM 2025 Conference}, pages
  592--608, 2025.

\end{thebibliography}

\appendix
\onecolumn
\definecolor{oursbg}{HTML}{E6EEF6}
\newcolumntype{L}{>{\raggedright\arraybackslash}X}                  %
\newcolumntype{P}[1]{>{\raggedright\arraybackslash}p{#1}}           %
\newcolumntype{N}[1]{w{r}{#1}}                                      %
\newcolumntype{O}[1]{>{\columncolor{oursbg}}w{r}{#1}}               %
\captionsetup[subtable]{font=footnotesize,skip=3pt,position=top}
\newcommand{\tabstyle}{\centering\footnotesize\setlength{\tabcolsep}{3.5pt}%
  \renewcommand{\arraystretch}{1.14}%
  \setlength{\aboverulesep}{0pt}\setlength{\belowrulesep}{0pt}}
\newcommand{\tband}[2]{\rowcolor{gray!15}\multicolumn{#1}{l}{\textbf{#2}} \\} %
\newcommand{\tabnote}[1]{\par\vspace{3pt}{\raggedright\scriptsize #1\par}}   %
\newcommand{\tabgap}{\par\vspace{7pt}}                                       %

\renewenvironment{table*}[1][]{\begin{table}[H]}{\end{table}}

\section{Component Validation}
\begin{table}[H]
  \tabstyle
  \caption{Kernel and collective timing error by device (MAPE, \%). The baseline uses a chip-level roofline for compute and a flat bandwidth model for collectives. Blue columns report \sys{}. The sample count $n$ refers to the configurations timed on each device.}
  \label{tab:fidelity:devices}
    \begin{tabularx}{\linewidth}{L r N{19pt}O{19pt} N{19pt}O{19pt} r N{19pt}O{19pt} N{19pt}O{19pt} r N{19pt}O{19pt} N{19pt}O{19pt}}
    \toprule
     & \multicolumn{5}{c}{\textbf{RTX PRO 6000}} & \multicolumn{5}{c}{\textbf{H200}} & \multicolumn{5}{c}{\textbf{B200}} \\
    \cmidrule(lr){2-6}\cmidrule(lr){7-11}\cmidrule(lr){12-16}
     &  & \multicolumn{2}{c}{\textbf{No prof.}} & \multicolumn{2}{c}{\textbf{Profiled}} &  & \multicolumn{2}{c}{\textbf{No prof.}} & \multicolumn{2}{c}{\textbf{Profiled}} &  & \multicolumn{2}{c}{\textbf{No prof.}} & \multicolumn{2}{c}{\textbf{Profiled}} \\
    \textbf{Benchmark set} & $n$ & \textbf{Base} & \textbf{Ours} & \textbf{Base} & \textbf{Ours} & $n$ & \textbf{Base} & \textbf{Ours} & \textbf{Base} & \textbf{Ours} & $n$ & \textbf{Base} & \textbf{Ours} & \textbf{Base} & \textbf{Ours} \\
    \midrule
    \tband{16}{Compute kernels}
    Fitted: GEMM & 396 & 26.5 & 10.5 & 21.2 & 8.0 & 264 & 20.9 & 12.2 & 11.3 & 10.3 & 396 & 44.8 & 17.1 & 16.6 & 13.4 \\
    Fitted: row-wise ops & 20 & 38.1 & 17.4 & 29.0 & 15.2 & 20 & 39.3 & 18.4 & 33.4 & 18.8 & 20 & 47.7 & 16.8 & 35.0 & 17.8 \\
    Held out: attention & 107 & 45.9 & 10.7 & 44.6 & 8.9 & 87 & 44.1 & 17.6 & 35.7 & 16.4 & 87 & 50.7 & 18.4 & 38.9 & 18.7 \\
    Held out: MoE & 105 & 10.9 & 6.5 & 13.2 & 7.6 & 70 & 33.8 & 20.3 & 30.9 & 20.8 & 105 & 41.0 & 15.2 & 34.5 & 10.9 \\
    \tband{16}{Network collectives}
    Fitted: small profile & 116 & 75.8 & 26.3 & 36.7 & 9.7 & 116 & 81.0 & 30.4 & 22.5 & 7.8 & 116 & 87.4 & 45.9 & 32.6 & 13.9 \\
    Held out: other message sizes & 824 & 81.3 & 26.8 & 37.7 & 9.8 & 824 & 87.6 & 35.6 & 21.6 & 8.8 & 824 & 91.8 & 49.5 & 30.3 & 12.7 \\
    Held out: other GPUs & 7{,}686 & 79.8 & 31.0 & 38.9 & 16.5 & 940 & 87.7 & 35.4 & 22.9 & 9.2 & 1{,}880 & 91.8 & 51.5 & 27.1 & 13.5 \\
    \bottomrule
  \end{tabularx}

\end{table}

\begin{table}[H]
  \centering
  \caption{H200 timing errors. (a)~Held-out kernels with and without fitting on 66 training kernels. MoE groups contain up to 64 tokens (decode), 65--1,024 (medium), or at least 1,536 (prefill). \emph{Cells won} counts kernel-family by wave-count or MoE layout by token-regime groups in which the tile model has lower error. (b)~Per-call MAPE and signed error in total transfer time (Sum) across 105,326 KV transfers in 18 serving runs.}
  \begin{subtable}[t]{0.44\textwidth}
    \tabstyle
    \caption{Kernel time, MAPE (\%)}
      \begin{tabularx}{\linewidth}{L N{26pt}O{26pt} N{26pt}O{26pt}}
    \toprule
     & \multicolumn{2}{c}{\textbf{No profiling}} & \multicolumn{2}{c}{\textbf{With profiling}} \\
    \cmidrule(lr){2-3}\cmidrule(lr){4-5}
    \textbf{Kernels} & \textbf{Roof.} & \textbf{Tile} & \textbf{Roof.} & \textbf{Tile} \\
    \midrule
    \tband{5}{Extended set (3{,}762 kernels)}
    GEMM (1{,}546) & 33.3 & \textbf{12.0} & 10.5 & \textbf{8.6} \\
    Attention (1{,}907) & 39.7 & \textbf{13.5} & 23.3 & \textbf{13.2} \\
    Row-wise (309) & 60.0 & \textbf{22.9} & 56.9 & \textbf{22.9} \\
    All & 38.7 & \textbf{13.7} & 20.8 & \textbf{12.1} \\
    Cells won & & 9 / 9 & & 9 / 9 \\
    \tband{5}{MoE set (1{,}020 layers)}
    Decode (570) & 29.2 & \textbf{11.7} & 12.8 & \textbf{10.9} \\
    Medium (310) & 36.5 & \textbf{18.4} & 24.8 & \textbf{15.9} \\
    Prefill (140) & 50.1 & \textbf{15.0} & 40.7 & \textbf{16.2} \\
    All & 34.3 & \textbf{14.2} & 20.3 & \textbf{13.1} \\
    Cells won & & 15 / 15 & & 15 / 15 \\
    \midrule
    Fitted parameters & 0 & 0 & 4 & 2 \\
    \bottomrule
  \end{tabularx}

  \end{subtable}\hfill
  \begin{subtable}[t]{0.54\textwidth}
    \tabstyle\setlength{\tabcolsep}{2.6pt}
    \caption{KV transfer time, error (\%)}
      \begin{tabularx}{\linewidth}{L r N{22pt}N{20pt} N{22pt}N{20pt} O{22pt}O{20pt}}
    \toprule
     & & \multicolumn{2}{c}{\textbf{Datasheet}} & \multicolumn{2}{c}{\textbf{Large copy}} & \multicolumn{2}{c}{\textbf{Ours}} \\
    \cmidrule(lr){3-4}\cmidrule(lr){5-6}\cmidrule(lr){7-8}
    \textbf{Model} & \textbf{Calls} & \textbf{MAPE} & \textbf{Sum} & \textbf{MAPE} & \textbf{Sum} & \textbf{MAPE} & \textbf{Sum} \\
    \midrule
    \tband{8}{Load (host to GPU)}
    Qwen3-8B & 22{,}839 & 19.2 & $-19.3$ & 9.9 & $+9.6$ & \textbf{1.2} & $-1.3$ \\
    Qwen3-30B-A3B & 23{,}288 & 19.4 & $-19.4$ & 9.5 & $+9.5$ & \textbf{1.4} & $-1.3$ \\
    \tband{8}{Store (GPU to host)}
    Qwen3-8B & 29{,}380 & 29.3 & $-28.8$ & 4.6 & $-3.3$ & \textbf{4.5} & $-2.7$ \\
    Qwen3-30B-A3B & 29{,}819 & 30.0 & $-31.4$ & 5.6 & $-6.8$ & \textbf{5.4} & $-5.9$ \\
    \bottomrule
  \end{tabularx}

  \end{subtable}
\end{table}

\begin{figure}[H]
  \centering
  \includegraphics[width=0.52\linewidth]{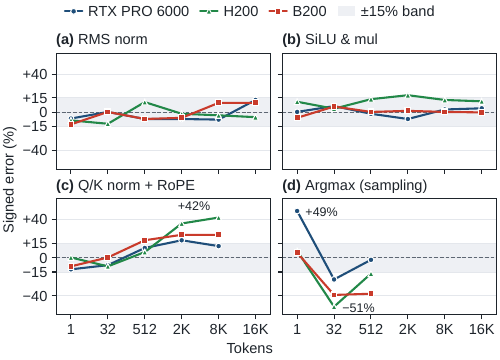}
  \caption{Signed timing error for fitted row-wise kernels across token counts. Shading marks errors within 15\% of measured time.}
\end{figure}
\begin{figure}[H]
  \centering
  \includegraphics[width=\linewidth]{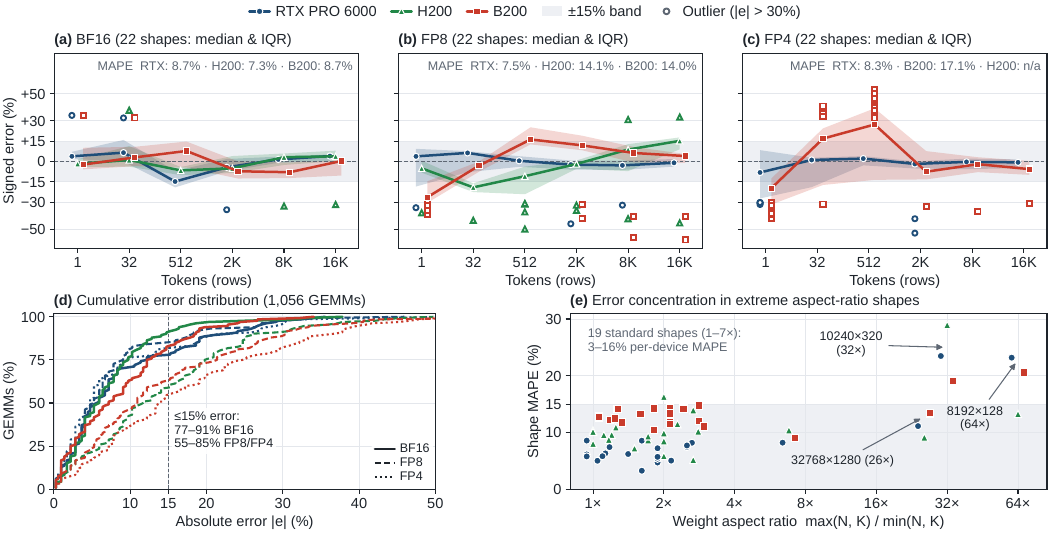}
  \caption{Timing error for 1,056 fitted GEMMs across 22 weight shapes. Panels (a--c) show median signed error and interquartile range by token count, (d) shows the distribution of absolute error, and (e) shows MAPE by weight aspect ratio.}
\end{figure}
\begin{figure}[H]
  \centering
  \includegraphics[width=\linewidth]{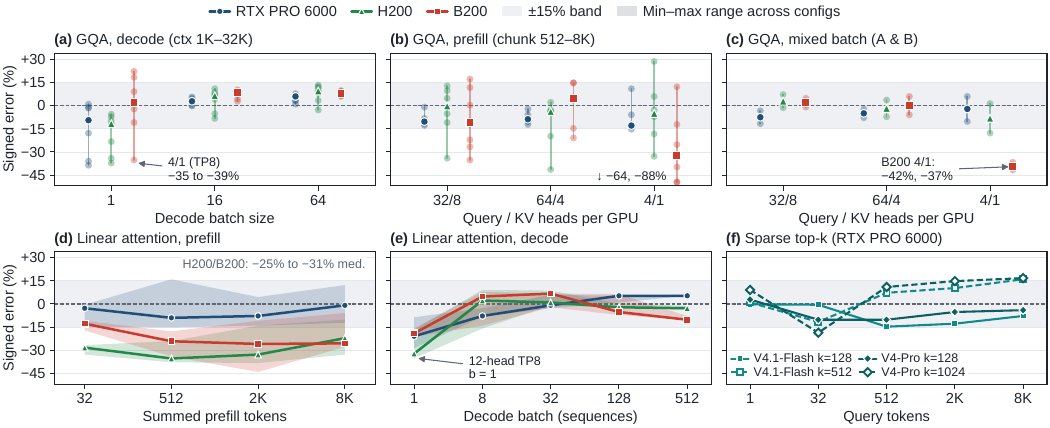}
  \caption{Timing error for 281 held-out attention measurements. Points and stems in (a--e) show medians and ranges across configurations. Panel (f) shows sparse attention on RTX PRO 6000.}
\end{figure}
\begin{figure}[H]
  \centering
  \includegraphics[width=\linewidth]{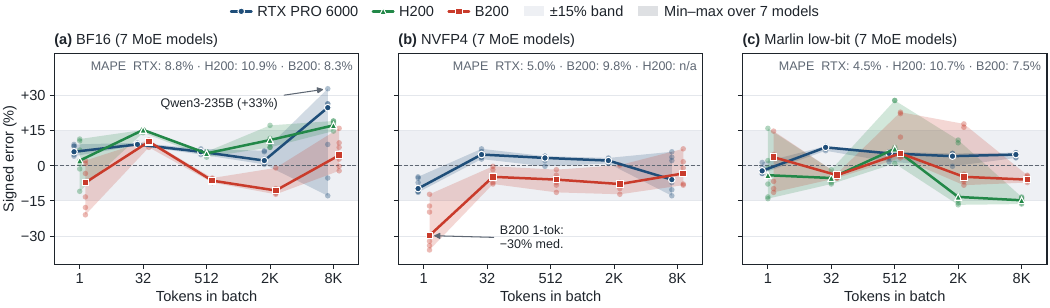}
  \caption{Held-out grouped GEMM timing errors by batch size and precision. Curves show medians across seven MoE architectures and shading spans the minimum and maximum.}
\end{figure}
\begin{table*}[!t]
\centering
\caption{Collective-time MAPE (\%) by GPU placement on RTX PRO 6000 for the flat link model (\emph{Flat}) and \sys{} (\emph{Ours}, blue). GPUs 0--3 and 4--7 are on separate CPU sockets. Calibration uses only the first row of~(a) ($n=116$).}
\label{tab:fidelity:network}
\begin{subtable}[t]{0.49\textwidth}
  \tabstyle\renewcommand{\arraystretch}{1.28}
  \caption{One node}
  \label{tab:fidelity:network:one}
  \begin{tabularx}{\linewidth}{L r N{25pt}O{25pt} N{25pt}O{25pt}}
    \toprule
     & & \multicolumn{2}{c}{\textbf{No profiling}} & \multicolumn{2}{c}{\textbf{With profiling}} \\
    \cmidrule(lr){3-4}\cmidrule(lr){5-6}
    \textbf{Placement} & $n$ & \textbf{Flat} & \textbf{Ours} & \textbf{Flat} & \textbf{Ours} \\
    \midrule
    \tband{6}{Fitted placements: GPUs (0,1) and (0--7)}
    Fitted: 4 message sizes & 116 & 75.8 & 26.3 & 36.7 & 9.7 \\
    Held out: 29 other sizes & 824 & 81.3 & 26.8 & 37.7 & 9.8 \\
    \tband{6}{Held-out placements}
    2 GPUs (0,2) & 470 & 80.5 & 30.6 & 27.8 & 10.9 \\
    2 GPUs (0,4) & 470 & 84.4 & 47.9 & 25.8 & 22.0 \\
    3 GPUs (0,1,2) & 470 & 83.4 & 27.4 & 32.9 & 15.1 \\
    4 GPUs (0,1,2,3) & 470 & 80.7 & 22.6 & 32.5 & 9.7 \\
    4 GPUs (0,1,4,5) & 470 & 80.7 & 22.8 & 32.1 & 9.7 \\
    4 GPUs (0,2,4,6) & 470 & 83.6 & 38.6 & 39.1 & 23.7 \\
    5 GPUs (0,1,2,3,4) & 470 & 82.8 & 26.6 & 42.3 & 15.9 \\
    6 GPUs (0,1,2,3,4,5) & 470 & 81.5 & 25.2 & 43.4 & 12.4 \\
    7 GPUs (0,1,2,3,4,5,6) & 470 & 82.9 & 28.0 & 47.9 & 15.7 \\
    \midrule
    \textbf{All held-out, one node} & 4{,}230 & 82.3 & 30.0 & 36.0 & 15.0 \\
    \bottomrule
  \end{tabularx}
\end{subtable}\hfill
\begin{subtable}[t]{0.49\textwidth}
  \tabstyle
  \caption{Several nodes over RoCE}
  \label{tab:fidelity:network:multi}
  \begin{tabularx}{\linewidth}{L r N{25pt}O{25pt} N{25pt}O{25pt}}
    \toprule
     & & \multicolumn{2}{c}{\textbf{No profiling}} & \multicolumn{2}{c}{\textbf{With profiling}} \\
    \cmidrule(lr){3-4}\cmidrule(lr){5-6}
    \textbf{Placement} & $n$ & \textbf{Flat} & \textbf{Ours} & \textbf{Flat} & \textbf{Ours} \\
    \midrule
    \tband{6}{2 nodes}
    1+1 GPUs & 160 & 76.6 & 39.6 & 19.8 & 25.5 \\
    2+2 GPUs & 416 & 77.1 & 23.3 & 28.5 & 11.3 \\
    4+4 GPUs & 160 & 71.6 & 33.3 & 32.7 & 14.5 \\
    8+8 GPUs & 416 & 77.1 & 29.0 & 52.5 & 16.4 \\
    \tband{6}{3 nodes}
    1+1+1 GPUs & 160 & 77.3 & 45.8 & 27.3 & 29.8 \\
    2+2+2 GPUs & 416 & 78.2 & 26.7 & 39.8 & 14.5 \\
    4+4+4 GPUs & 160 & 73.0 & 34.7 & 40.2 & 15.5 \\
    8+8+8 GPUs & 416 & 78.7 & 34.2 & 58.1 & 21.1 \\
    \tband{6}{4 nodes}
    1+1+1+1 GPUs & 160 & 73.9 & 42.7 & 27.7 & 25.4 \\
    2+2+2+2 GPUs & 416 & 76.7 & 24.6 & 42.5 & 12.0 \\
    4+4+4+4 GPUs & 160 & 71.9 & 33.0 & 41.8 & 14.7 \\
    8+8+8+8 GPUs & 416 & 78.5 & 42.1 & 59.1 & 28.6 \\
    \midrule
    \textbf{All multi-node} & 3{,}456 & 76.7 & 32.3 & 42.5 & 18.3 \\
    \textbf{All held-out placements} & 7{,}686 & 79.8 & 31.0 & 38.9 & 16.5 \\
    \bottomrule
  \end{tabularx}
\end{subtable}
\end{table*}

\begin{figure}[H]
  \centering
  \includegraphics[width=\linewidth]{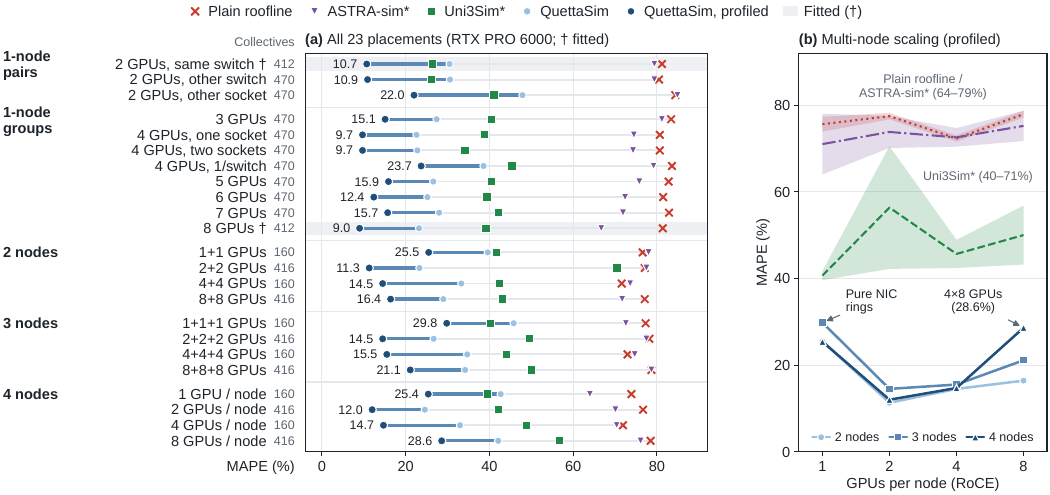}
  \caption{Collective-time MAPE across 23 RTX PRO 6000 placements. Calibration placements are scored on held-out message sizes. External simulators are scored on supported collectives.}
\end{figure}

\section{Serving Validation}
\begin{table*}[!t]
\centering
\caption{Serving fidelity on RTX PRO 6000. (a)~Qwen3.8-Flash-Next with TP8 on eight GPUs at session arrival rates $\lambda$ (sessions/s); the p95 TTFT MAPE is 5.4\% with offload and 19.4\% without it. (b)~Qwen3.8-27B on four GPUs, averaged over 8, 16, 32, and 64 terminal-agent sessions.}
\label{tab:serving-mechanisms}
\begin{subtable}[t]{0.49\textwidth}
  \tabstyle
  \caption{Closed-loop scheduling, measured (\emph{real}) and simulated (\emph{sim})}
  \label{tab:fidelity:scheduler}
  \begin{tabularx}{\linewidth}{L N{21pt}O{21pt} N{21pt}O{21pt} N{19pt}O{19pt} N{22pt}O{22pt}}
    \toprule
     & \multicolumn{2}{c}{\textbf{Running}} & \multicolumn{2}{c}{\textbf{Tok./step}} & \multicolumn{2}{c}{\textbf{Hit (\%)}} & \multicolumn{2}{c}{\textbf{TTFT p95 (s)}} \\
    \cmidrule(lr){2-3}\cmidrule(lr){4-5}\cmidrule(lr){6-7}\cmidrule(lr){8-9}
    \textbf{$\lambda$} & \textbf{real} & \textbf{sim} & \textbf{real} & \textbf{sim} & \textbf{real} & \textbf{sim} & \textbf{real} & \textbf{sim} \\
    \midrule
    \tband{9}{With host KV offload (384\,GiB)}
    0.05 & 43.4 & 42.0 & 53.1 & 53.8 & 92.1 & 92.1 & 0.48 & 0.52 \\
    0.10 & 54.5 & 53.2 & 62.9 & 63.7 & 91.7 & 91.7 & 0.57 & 0.60 \\
    0.20 & 62.5 & 61.3 & 71.3 & 71.9 & 90.9 & 90.9 & 0.70 & 0.68 \\
    0.30 & 65.6 & 63.8 & 74.6 & 75.9 & 90.6 & 90.8 & 0.79 & 0.72 \\
    0.35 & 65.6 & 64.5 & 75.9 & 75.8 & 90.7 & 90.7 & 0.74 & 0.72 \\
    \tband{9}{Without offload}
    0.05 & 44.8 & 43.5 & 70.8 & 69.6 & 85.3 & 85.9 & 1.83 & 1.86 \\
    0.10 & 60.8 & 59.7 & 118.0 & 120.7 & 73.1 & 73.1 & 3.18 & 4.85 \\
    0.20 & 73.2 & 72.8 & 166.7 & 167.7 & 61.5 & 61.6 & 5.62 & 5.95 \\
    0.30 & 76.5 & 75.9 & 178.9 & 179.8 & 59.6 & 59.9 & 5.85 & 7.56 \\
    0.35 & 77.3 & 76.7 & 183.7 & 182.9 & 58.7 & 59.3 & 6.35 & 6.85 \\
    \bottomrule
  \end{tabularx}
\end{subtable}\hfill
\begin{subtable}[t]{0.49\textwidth}
  \tabstyle\renewcommand{\arraystretch}{1.7}
  \caption{Cumulative ablation, mean error}
  \label{tab:fidelity-ladder}
  \begin{tabularx}{\linewidth}{L l rrr}
    \toprule
    \textbf{Configuration} & \textbf{Type} & \textbf{TTFT} & \textbf{TPOT} & \textbf{Tok/s} \\
    \midrule
    One logical device, roofline timing & Baseline & 91\% & 83\% & 1077\% \\
    + closed-loop scheduling & Technique & 81\% & 77\% & 32\% \\
    + separate engines & Feature & 40\% & 59\% & 23\% \\
    + TP2 per engine & Feature & 76\% & 58\% & 20\% \\
    + host KV offload & Feature & 40\% & 57\% & 22\% \\
    \rowcolor{oursbg}
    + compute and network models & Technique & 10\% & 8\% & 2\% \\
    \bottomrule
  \end{tabularx}
  \tabnote{\emph{Feature}: a mechanism of the served system that \sys{} must represent. \emph{Technique}: a modeling method that \sys{} introduces to simulate it accurately. Each row adds one of them to the row above, and the last row is the full simulator.}
\end{subtable}
\end{table*}

\begin{table*}[!t]
\centering
\caption{Serving Qwen3-32B (BF16, TP1) on one GPU. Blue columns are \sys{} with unprofiled architecture-aware defaults (\emph{Default}) and with standalone microbenchmark calibration (\emph{Profiled}); parentheses give the signed error against the measurement. Runs at concurrency $C=1$ calibrate the host dispatch floors, so MAPE covers only the held-out runs with $C > 1$.}
\label{tab:single-gpu}
\begin{subtable}[t]{\textwidth}
  \tabstyle
  \caption{AMD MI300X}
  \label{tab:mi300x-gt-vs-lite}
  \begin{tabularx}{\linewidth}{L c N{40pt} O{58pt}O{58pt} N{40pt} O{58pt}O{58pt}}
    \toprule
     & & \multicolumn{3}{c}{\textbf{TTFT p50 (ms)}} & \multicolumn{3}{c}{\textbf{TPOT p50 (ms)}} \\
    \cmidrule(lr){3-5}\cmidrule(lr){6-8}
    \textbf{Workload (in / out)} & $C$ & \textbf{Measured} & \textbf{Default} & \textbf{Profiled} & \textbf{Measured} & \textbf{Default} & \textbf{Profiled} \\
    \midrule
    \tband{8}{Default ROCm attention (\texttt{ROCM\_ATTN})}
    1K / 128 & 1 & 164 & 121 ($-$26\%) & 141 ($-$14\%) & 17.82 & 15.75 ($-$12\%) & 18.20 (+2\%) \\
    1K / 128 & 4 & 435 & 365 ($-$16\%) & 504 (+16\%) & 21.75 & 16.16 ($-$26\%) & 18.71 ($-$14\%) \\
    1K / 128 & 16 & 1{,}950 & 1{,}333 ($-$32\%) & 1{,}945 (0\%) & 24.20 & 16.99 ($-$30\%) & 21.57 ($-$11\%) \\
    1K / 128 & 64 & 4{,}813 & 2{,}958 ($-$39\%) & 4{,}265 ($-$11\%) & 61.49 & 46.68 ($-$24\%) & 52.59 ($-$14\%) \\
    8K / 32 & 1 & 1{,}377 & 926 ($-$33\%) & 1{,}262 ($-$8\%) & 17.85 & 16.34 ($-$8\%) & 18.94 (+6\%) \\
    8K / 32 & 4 & 4{,}125 & 2{,}003 ($-$51\%) & 2{,}735 ($-$34\%) & 80.01 & 69.90 ($-$13\%) & 92.27 (+15\%) \\
    \midrule
    \textbf{Held-out MAPE ($C > 1$)} &  &  & 34.4\% & \textbf{15.3\%} &  & 23.1\% & \textbf{13.7\%} \\
    \tband{8}{AITER FlashAttention (\texttt{ROCM\_AITER\_FA})}
    1K / 128 & 1 & 161 & 116 ($-$28\%) & 137 ($-$15\%) & 18.00 & 15.75 ($-$13\%) & 18.20 (+1\%) \\
    1K / 128 & 4 & 457 & 350 ($-$23\%) & 491 (+7\%) & 21.65 & 16.16 ($-$25\%) & 18.71 ($-$14\%) \\
    1K / 128 & 16 & 1{,}650 & 1{,}280 ($-$22\%) & 1{,}895 (+15\%) & 25.79 & 16.99 ($-$34\%) & 21.57 ($-$16\%) \\
    1K / 128 & 64 & 4{,}828 & 2{,}847 ($-$41\%) & 4{,}163 ($-$14\%) & 54.99 & 45.93 ($-$16\%) & 51.94 ($-$6\%) \\
    8K / 32 & 1 & 1{,}175 & 726 ($-$38\%) & 1{,}078 ($-$8\%) & 18.00 & 16.34 ($-$9\%) & 18.94 (+5\%) \\
    8K / 32 & 4 & 3{,}206 & 1{,}570 ($-$51\%) & 2{,}334 ($-$27\%) & 60.31 & 58.17 ($-$4\%) & 81.45 (+35\%) \\
    \midrule
    \textbf{Held-out MAPE ($C > 1$)} &  &  & 34.5\% & \textbf{15.8\%} &  & 19.9\% & \textbf{17.6\%} \\
    \bottomrule
  \end{tabularx}
\end{subtable}
\tabgap
\begin{subtable}[t]{\textwidth}
  \tabstyle
  \caption{NVIDIA B300 (FlashInfer attention)}
  \label{tab:b300-gt-vs-lite}
  \begin{tabularx}{\linewidth}{L c N{40pt} O{58pt}O{58pt} N{40pt} O{58pt}O{58pt}}
    \toprule
     & & \multicolumn{3}{c}{\textbf{TTFT p50 (ms)}} & \multicolumn{3}{c}{\textbf{TPOT p50 (ms)}} \\
    \cmidrule(lr){3-5}\cmidrule(lr){6-8}
    \textbf{Workload (in / out)} & $C$ & \textbf{Measured} & \textbf{Default} & \textbf{Profiled} & \textbf{Measured} & \textbf{Default} & \textbf{Profiled} \\
    \midrule
    1K / 128 & 1 & 57 & 81 (+41\%) & 61 (+6\%) & 13.05 & 11.45 ($-$12\%) & 12.31 ($-$6\%) \\
    1K / 128 & 4 & 146 & 261 (+78\%) & 188 (+29\%) & 13.56 & 11.61 ($-$14\%) & 12.48 ($-$8\%) \\
    1K / 128 & 16 & 603 & 985 (+63\%) & 701 (+16\%) & 14.97 & 12.32 ($-$18\%) & 12.85 ($-$14\%) \\
    1K / 128 & 64 & 2{,}157 & 2{,}126 ($-$1\%) & 1{,}518 ($-$30\%) & 23.57 & 29.42 (+25\%) & 24.72 (+5\%) \\
    8K / 32 & 1 & 439 & 554 (+26\%) & 404 ($-$8\%) & 13.35 & 11.73 ($-$12\%) & 12.62 ($-$5\%) \\
    8K / 32 & 4 & 1{,}183 & 1{,}199 (+1\%) & 872 ($-$26\%) & 30.91 & 43.79 (+42\%) & 35.91 (+16\%) \\
    \midrule
    \textbf{Held-out MAPE ($C > 1$)} &  &  & 36.1\% & \textbf{25.2\%} &  & 24.6\% & \textbf{10.8\%} \\
    \bottomrule
  \end{tabularx}
\end{subtable}
\end{table*}

\begin{table*}[!t]
\centering
\caption{Multi-GPU serving fidelity. (a)~$n$ counts workload and concurrency cells. The main suite covers SWE-bench and Deep Research at concurrencies 1, 4, 16, and 64, in both BF16 and FP8 on RTX PRO 6000. The NVFP4 rows cover Muse-Spark-Open at $C=32$ and Beam-1.0-501B on four agent traces at $C \in \{8, 32, 64\}$. Blue columns are \sys{} with unprofiled architecture-aware defaults and with kernel constants calibrated on standalone microbenchmarks. \emph{Plain roofline} uses datasheet peaks, and LLMServingSim~2.0 (\emph{LSS}) runs its vLLM-style scheduler over ASTRA-sim on the 32 cells it supports~($\dagger$). Bold marks the lowest error. (b)~Qwen3.8-2.4T (NVFP4) on 12 RTX PRO 6000 nodes over RoCE, serving SWE-bench.}
\label{tab:multi-gpu}
\begin{subtable}[t]{\textwidth}
  \tabstyle
  \caption{One node, MAPE (\%) of median TTFT and TPOT}
  \label{tab:mape-ttft-tpot}
  \begin{tabularx}{\linewidth}{l L l r O{25pt}O{25pt} O{25pt}O{25pt} N{25pt}N{25pt} N{25pt}N{25pt}}
    \toprule
     & & & & \multicolumn{2}{c}{\textbf{Ours, default}} & \multicolumn{2}{c}{\textbf{Ours, profiled}} & \multicolumn{2}{c}{\textbf{Plain roofline}} & \multicolumn{2}{c}{\textbf{LSS~2.0}} \\
    \cmidrule(lr){5-6}\cmidrule(lr){7-8}\cmidrule(lr){9-10}\cmidrule(lr){11-12}
    \textbf{GPU} & \textbf{Model} & \textbf{Layout} & $n$ & \textbf{TTFT} & \textbf{TPOT} & \textbf{TTFT} & \textbf{TPOT} & \textbf{TTFT} & \textbf{TPOT} & \textbf{TTFT} & \textbf{TPOT} \\
    \midrule
    \tband{12}{Main suite}
    B200 & DeepSeek-V4.1-Flash & TP2 & 8 & 12.1 & 27.7 & \textbf{10.8} & \textbf{19.8} & 70.2 & 59.7 & -- & -- \\
    B200 & DeepSeek-V4.1-Flash & TP4 & 8 & \textbf{8.7} & 34.7 & 15.5 & \textbf{27.8} & 40.3 & 56.6 & -- & -- \\
    B200 & DeepSeek-V4.1-Flash & TP8+EP & 8 & \textbf{15.9} & 20.4 & 16.7 & \textbf{15.9} & 44.8 & 65.8 & -- & -- \\
    B200 & Qwen3.8-Flash-Next & DP4+EP & 8 & 28.7 & 28.0 & \textbf{27.3} & \textbf{24.3} & 63.1 & 56.2 & -- & -- \\
    B200 & Qwen3.8-Flash-Next & DP8+EP & 8 & 30.5 & 23.4 & \textbf{26.1} & \textbf{20.6} & 61.3 & 62.1 & -- & -- \\
    B200 & Qwen3.8-Flash-Next & TP4 & 8 & \textbf{14.5} & 32.4 & 14.8 & \textbf{22.2} & 56.3 & 56.0 & -- & -- \\
    H200 & DeepSeek-V4.1-Flash & TP8+EP & 8 & 21.7 & \textbf{19.8} & \textbf{21.3} & 25.5 & 69.0 & 72.0 & 45.4 & 51.3 \\
    H200 & Qwen3.8-Flash-Next & DP8+EP & 8 & 19.0 & 33.6 & \textbf{18.9} & \textbf{19.8} & 59.0 & 78.3 & 47.3 & 20.9 \\
    RTX PRO 6000 & Qwen3.8-Flash-Next & DP8+EP & 16 & 31.5 & 44.3 & \textbf{19.0} & \textbf{14.8} & 78.0 & 54.4 & 76.0 & 61.2 \\
    \midrule
    \multicolumn{3}{l}{\textbf{Weighted mean of the main suite}} & 80 & 21.4 & 30.9 & \textbf{18.9} & \textbf{20.6} & 62.0 & 61.6 & 61.2$^\dagger$ & 48.7$^\dagger$ \\
    \tband{12}{NVFP4 deployments}
    H200 & Muse-Spark-Open (NVFP4) & TP8+EP & 1 & 49.3 & 24.2 & \textbf{49.1} & \textbf{22.1} & 86.2 & 87.9 & -- & -- \\
    RTX PRO 6000 & Beam-1.0-501B (NVFP4) & TP4 & 11 & \textbf{34.3} & 13.8 & 38.8 & 28.9 & 53.0 & \textbf{13.4} & -- & -- \\
    \bottomrule
  \end{tabularx}
\end{subtable}
\tabgap
\begin{subtable}[t]{\textwidth}
  \tabstyle
  \caption{12 nodes with 96 GPUs, measured / simulated (signed error)}
  \label{tab:fidelity-cross-node}
  \begin{tabularx}{\linewidth}{L r N{105pt}N{105pt}N{105pt}}
    \toprule
    \textbf{Deployment} & \textbf{Sessions} & \textbf{Output tok/s} & \textbf{TTFT p50 (ms)} & \textbf{TPOT p50 (ms)} \\
    \midrule
    \tband{5}{Colocated}
    B: 4$\times$(PP3, TP8) & 96 & 789 / 768 ($-$2.7\%) & 837 / 911 (+8.9\%) & 68.3 / 70.3 (+3.0\%) \\
     & 192 & 1{,}109 / 1{,}058 ($-$4.6\%) & 888 / 955 (+7.5\%) & 101.4 / 104.6 (+3.2\%) \\
    E: 3$\times$(PP4, TP8) & 96 & 682 / 713 (+4.4\%) & 847 / 903 (+6.5\%) & 80.2 / 80.1 ($-$0.1\%) \\
     & 192 & 980 / 995 (+1.5\%) & 909 / 940 (+3.3\%) & 118.9 / 119.9 (+0.9\%) \\
    \tband{5}{Prefill and decode on separate engines linked by RDMA}
    C: 3 prefill + 1 decode & 96 & 585 / 588 (+0.6\%) & 1{,}255 / 1{,}123 ($-$10.5\%) & 92.2 / 98.5 (+6.8\%) \\
     & 192 & 875 / 822 ($-$6.1\%) & 1{,}625 / 1{,}242 ($-$23.5\%) & 123.9 / 146.6 (+18.3\%) \\
    D: 2 prefill + 2 decode & 96 & 848 / 768 ($-$9.4\%) & 1{,}820 / 1{,}213 ($-$33.4\%) & 58.9 / 64.2 (+9.1\%) \\
     & 192 & 1{,}293 / 1{,}159 ($-$10.4\%) & 2{,}860 / 1{,}702 ($-$40.5\%) & 81.2 / 96.6 (+19.0\%) \\
    \bottomrule
  \end{tabularx}
\end{subtable}
\end{table*}

\begin{table*}[!t]
\centering
\caption{End-to-end checks. (a)~Prefill on one eight-GPU RTX PRO 6000 node and decode on another, serving Qwen3.8-Flash-Next (FP8, TP4$\to$TP4), with KV blocks sent live by NIXL over RoCE or stitched. Latencies are request medians, and the live baseline with 32 users averages two runs. (b)~The groups of \Cref{fig:fidelity-e2e}. The one-GPU group contains 30 runs, the single-node group 633, and the 12-node group eight.}
\label{tab:e2e-checks}
\begin{subtable}[t]{0.49\textwidth}
  \tabstyle
  \caption{Stitched measurement against live RDMA transfer}
  \label{tab:fidelity-stitched}
  \begin{tabularx}{\linewidth}{L rrrr}
    \toprule
    \textbf{Mode} & \textbf{Tok/s} & \textbf{TTFT (ms)} & \textbf{TPOT (ms)} & \textbf{E2E (ms)} \\
    \midrule
    \tband{5}{1 user, 1K-token prompt}
    Live NIXL & 119 & 96.0 & 7.93 & 2{,}118 \\
    Stitched & 112 & 94.7 & 7.93 & 2{,}116 \\
    Rel.\ diff. & $-$6\% & $-$1\% & 0\% & 0\% \\
    \tband{5}{8 users, 8K-token prompt}
    Live NIXL & 249 & 2{,}896 & 10.04 & 4{,}133 \\
    Stitched & 249 & 2{,}778 & 10.29 & 4{,}050 \\
    Rel.\ diff. & 0\% & $-$4\% & +3\% & $-$2\% \\
    \tband{5}{32 users, closed loop}
    Live NIXL & 1{,}167 & 117 & 17.2 & 4{,}512 \\
    Stitched & 1{,}112 & 113 & 18.6 & 4{,}863 \\
    Rel.\ diff. & $-$5\% & $-$3\% & +8\% & +8\% \\
    \bottomrule
  \end{tabularx}
\end{subtable}\hfill
\begin{subtable}[t]{0.49\textwidth}
  \tabstyle\renewcommand{\arraystretch}{1.36}
  \caption{Profiled \sys{} by metric, MAPE}
  \label{tab:fidelity:metric-breakdown}
  \begin{tabularx}{\linewidth}{L rrr}
    \toprule
    \textbf{Group} & \textbf{TTFT} & \textbf{TPOT} & \textbf{Output tok/s} \\
    \midrule
    \tband{4}{Cluster size}
    One GPU & 13.7\% & 8.0\% & 6.0\% \\
    One node & 22.8\% & 20.9\% & 17.7\% \\
    12 nodes & 17.0\% & 7.5\% & 5.0\% \\
    \tband{4}{Cluster type}
    Homogeneous & 22.3\% & 20.0\% & 17.0\% \\
    Heterogeneous & 43.3\% & 30.8\% & 18.3\% \\
    \tband{4}{KV offload}
    No KV offload & 10.0\% & 5.0\% & 4.0\% \\
    With KV offload & 13.3\% & 11.3\% & 4.3\% \\
    \bottomrule
  \end{tabularx}
\end{subtable}
\end{table*}

\section{Simulated Serving Load Sweeps}
\renewenvironment{figure*}[1][]{\begin{figure}[H]}{\end{figure}}
\begin{figure*}[!t]
  \centering
  \includegraphics[width=\textwidth]{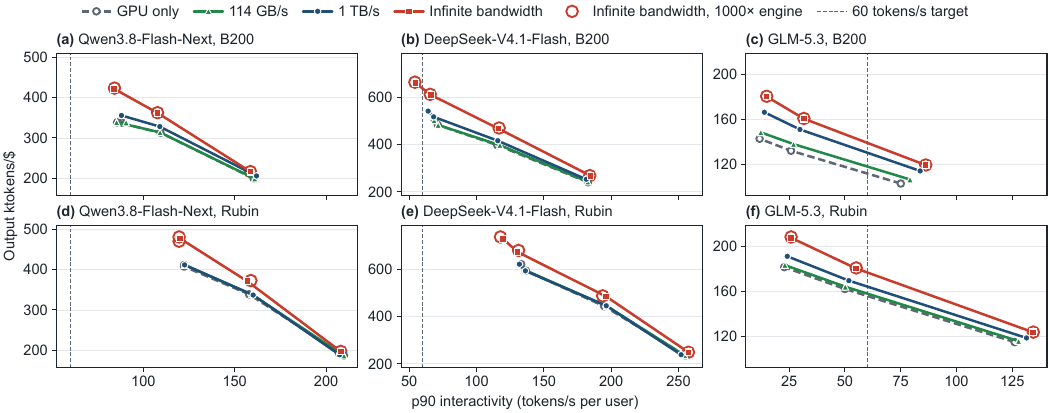}
  \caption{Load sweeps on SWE-bench for the deployments in \Cref{fig:optical-link}, on eight B200 GPUs~(a--c) and eight Rubin GPUs~(d--f). Each curve joins the simulated loads of one deployment, and the number of concurrent sessions grows from right to left. Qwen and DeepSeek use four prefill and four decode GPUs; GLM colocates both phases on eight GPUs. Each eligible GEMM runs on the faster of the GPU and the optical engine. Links are PCIe Gen6 (114\,GB/s per direction), NVLink~5-class (1\,TB/s per direction, 500\,ns latency), and ideal (infinite bandwidth, zero latency). Curves use an engine with $10\times$ Rubin's dense BF16 peak. Rings show the $1000\times$ engine on the ideal link; on the other links, the two engines give the same points.}
  \label{fig:optical-full-curves}
\end{figure*}

\begin{figure*}[!t]
  \centering
  \includegraphics[width=\textwidth]{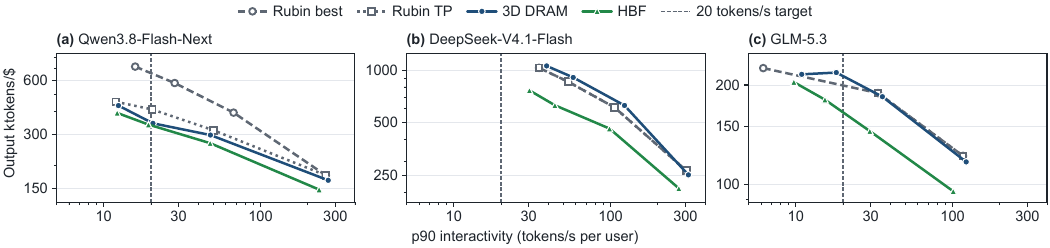}
  \caption{SWE-bench load sweeps for the Rubin memory designs in
  \Cref{fig:stack3d-cost}. At 123 tokens/s per user, DeepSeek delivers
  627k output tokens per dollar with stacked DRAM versus 544k on the
  best HBM4-only Rubin curve, a 15\% gain. The HBM4 value is interpolated
  on the log--log axes at the stacked DRAM point. The two Rubin baselines
  coincide for DeepSeek and for GLM above 33 tokens/s per user.}
  \label{fig:stack3d-full-curves}
\end{figure*}

\end{document}